\documentclass[%
 reprint,
 superscriptaddress,
 amsmath,amssymb,
 aps,
 prx,
]{revtex4-2}

\usepackage[colorlinks=true,
            linkcolor=blue,
            citecolor=blue,
            urlcolor=blue]{hyperref}

\usepackage{graphicx}
\usepackage{dcolumn}
\usepackage{bm}

\begin{document}

\title{Elastocapillary Dynamics of Twistable Filaments in Multicomponent Fluids}

\author{Sihan Liu}
 \affiliation{Department of Mechanical and Aerospace Engineering, Princeton University, Princeton, NJ 08544, USA}
 \affiliation{Department of Physics, University of California San Diego, La Jolla, CA 92093, USA}

\author{Andrej Ko\v{s}mrlj}
 \email{andrej@princeton.edu}
 \affiliation{Department of Mechanical and Aerospace Engineering, Princeton University, Princeton, NJ 08544, USA}
 \affiliation{Princeton Materials Institute, Princeton University, Princeton, NJ 08544, USA}

\author{Hongbo Zhao}
 \email{hongbo@ucsd.edu}
 \affiliation{Department of Physics, University of California San Diego, La Jolla, CA 92093, USA}
 \affiliation{Department of Chemistry, University of California San Diego, La Jolla, CA 92093, USA}
 
\date{\today}

\begin{abstract}
The elastocapillary interaction between a flexible filament and a surrounding multicomponent liquid is a fundamental problem in soft matter mechanics. A typical biological realization is DNA, whose semi-flexible structure interacts intimately with complex protein environments during genome organization. Unlike conventional polymer models that neglect torsional elasticity, DNA can store torsional stress due to its double-helical structure. Such stress can be generated during transcription and replication, leading to supercoiling. However, the thermodynamic coupling between supercoiling and the surrounding complex fluid, relevant to processes such as the formation of transcriptional condensates and chromosome segregation, remains largely unexplored. Here, we develop a theoretical continuum framework to simulate the elastocapillary dynamics of a twistable elastic rod coupled to a multicomponent phase field. By constructing a unified free energy functional that integrates the stretching, bending, and twisting elasticity of the filament with Flory--Huggins mixing thermodynamics and interfacial gradient energies, we capture the intricate feedback between mechanical stress and local component volume fractions. Using this model, we demonstrate that torsional stress promotes filament compaction through its coupling to the surrounding fluid. Beyond genome organization, this framework provides a general platform for investigating the interplay of filament elasticity and phase behavior in both microscopic and macroscopic elastocapillary systems.
\end{abstract}

\maketitle

\section{Introduction}

\begin{figure*}[!t]
	\centering
	\includegraphics[width=1\linewidth]{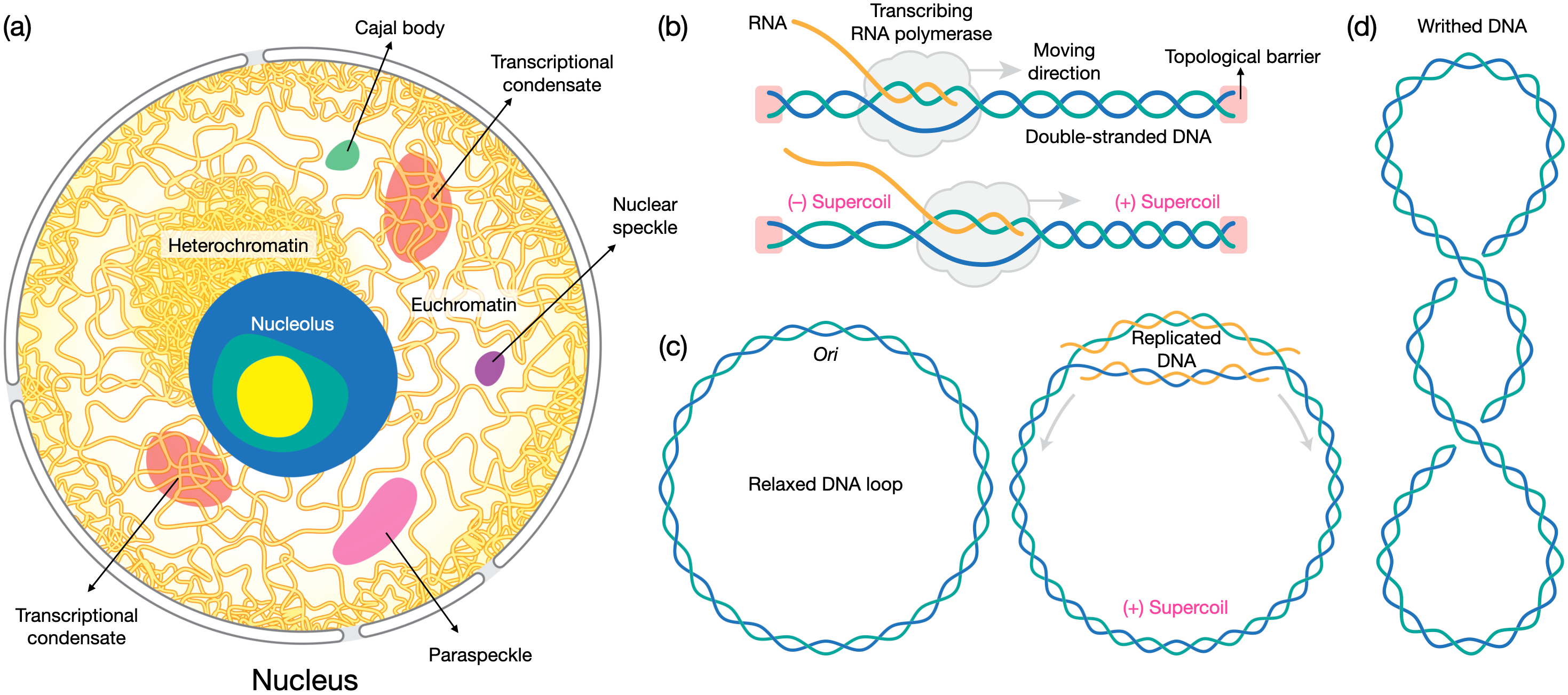}
	\caption{
    Biological context of chromatin elastocapillarity and the generation of torsional stress. (a) Schematic representation of chromatin organization in the eukaryotic nucleus. The colored blobs represent various biomolecular condensates, including the nucleolus, Cajal bodies, nuclear speckles, and transcriptional condensates. Interactions between semiflexible chromatin fibers and protein-rich condensates can influence the spatial organization of chromatin. Similar DNA--protein interactions also occur in other cellular environments, including the bacterial nucleoid. (b) Generation of torsional stress during transcription. As RNA polymerase translocates along the DNA double helix, its rotation around the DNA axis can be hindered by the associated transcription machinery. When DNA rotation is also restricted by topological barriers, positive supercoiling accumulates ahead of the polymerase and negative supercoiling behind it. (c) Generation of torsional stress during DNA replication. As replication forks advance from the origin of replication (Ori), unwinding of the double helix can generate positive supercoiling in the unreplicated DNA ahead of the forks in a closed DNA loop. (d) Plectoneme formation. Sufficient torsional stress can induce DNA buckling into superhelical, writhed structures known as plectonemes, providing a structural response to the torsional constraints illustrated in (b) and (c).
    }
	\label{Fig:intro}
\end{figure*}

The mechanical interplay between flexible filaments and fluid interfaces is governed by elastocapillarity---a delicate energetic competition between the elastic deformation of a solid and the interfacial tension of a liquid \cite{bico2018elastocapillarity}. This competition drives ubiquitous processes such as the capillary bundling of wet hair \cite{bico2004elastocapillary, ha2020hydrodynamic}, the spooling of spider silk within liquid droplets \cite{elettro2016drop}, and the fabrication of mechanically reinforced hydrogels via phase separation \cite{xu2023tough, shao2026harnessing}. In recent years, with the growing recognition of biomolecular condensates---membraneless compartments that can form through liquid--liquid phase separation \cite{hyman2014liquid, banani2017biomolecular, shin2017liquid, bracha2019probing, nozawa2020nuclear, mehta2022liquid}---elastocapillary interactions have attracted increasing attention in cellular biology, particularly in genome organization across diverse cellular environments, from the bacterial nucleoid \cite{martin2024dna, zhao2024phase} to the eukaryotic nucleus \cite{strom2017phase, zhao2025condensate, gouveia2022capillary}. For instance, within the eukaryotic nucleus, semiflexible chromatin fibers are embedded in a complex, multicomponent nucleoplasmic environment, where nuclear proteins and other molecules can assemble into biomolecular condensates (Fig.~\ref{Fig:intro}a). When these condensates wet chromatin fibers, the resulting elastocapillary forces can reshape their spatial organization \cite{strom2017phase, gouveia2022capillary, zhao2025condensate}. Depending on the local physical parameters, these interactions can contribute to diverse functional outcomes. For instance, condensates involving heterochromatin-associated proteins, such as HP1, can promote chromatin clustering and compaction, contributing to the formation of heterochromatin domains associated with transcriptional repression \cite{grewal2007heterochromatin, machida2018structural, falk2019heterochromatin}. In contrast, the localized clustering of transcription factors and coactivators can drive the formation of transcriptional condensates \cite{shrinivas2019enhancer, henninger2021rna}. These dynamic compartments can locally concentrate transcriptional machinery, including RNA polymerase II, and facilitate the regulation of gene expression \cite{shrinivas2019enhancer, henninger2021rna}.

In addition to bending and stretching elasticity, DNA possesses torsional elasticity arising from its double-helical structure, allowing it to accumulate torsional stress when rotationally constrained \cite{nelson1999transport, van2012dynamics}. Such stress is naturally generated during fundamental biological processes, including transcription and replication \cite{vologodskii1994conformational, peter1998structure, witz2010dna, koster2010cellular, ma2016dna, dorman2019dna}. As shown in Fig.~\ref{Fig:intro}b, during active transcription, RNA polymerase tracks the helical groove of DNA, requiring relative rotation between the polymerase and DNA \cite{koster2010cellular, ma2016dna, dorman2019dna}. When rotation of the polymerase around DNA is hindered by the nascent RNA and associated proteins, and DNA itself is rotationally constrained, transcription generates positive supercoiling ahead of the polymerase and negative supercoiling behind it \cite{koster2010cellular, ma2016dna, dorman2019dna}. Similarly, as illustrated in Fig.~\ref{Fig:intro}c for a circular bacterial chromosome, DNA replication requires the unwinding of the double helix by helicases to expose template strands for nascent DNA synthesis \cite{peter1998structure, witz2010dna, koster2010cellular}. As the replication forks advance, this unwinding can continuously generate positive supercoiling in the remaining unreplicated DNA \cite{peter1998structure, witz2010dna, koster2010cellular}. To relieve the accumulated torsional stress and ensure the progression of essential biological processes, cells utilize topoisomerases, including DNA gyrase in bacteria, to regulate DNA supercoiling \cite{drlica1997dna, junier2023dna}. Without sufficient topoisomerase activity, excessive torsional stress can impede or stall transcription and replication machinery \cite{koster2010cellular, junier2023dna}. The dynamic balance between supercoiling generation and relaxation allows DNA to maintain a finite degree of supercoiling \cite{koster2010cellular, junier2023dna}. Under suitable conditions, the accumulated torsional stress can drive DNA buckling into writhed configurations known as plectonemes, as illustrated in Fig.~\ref{Fig:intro}d \cite{boles1990structure, bednar1994twist, vologodskii1994conformational}.

The physical coupling between DNA elasticity and the surrounding protein environment remains a fundamental theoretical challenge \cite{broedersz2014modeling, lecrivain2020eulerian, castaneda2019actin, shin2017liquid}. Traditionally, interactions between DNA and proteins have been investigated using microscopic methods, such as molecular dynamics and Monte Carlo simulations \cite{brackley2013nonspecific, broedersz2014condensation, walter2021supercoiled, fujishiro2022generation, sommer2022polymer, connolley2023partition, tortora2023hp1, takaki2025active, wei2026supercoils}. In many polymer-based models, DNA is represented by a flexible chain with stretching and bending elasticity, while torsional degrees of freedom are often neglected. Although some models explicitly incorporate torsional elasticity, capturing its interplay with the collective phase behavior of the surrounding fluid remains challenging. While microscopic approaches are powerful for resolving molecular-scale interactions, their computational cost can limit access to the large spatial and temporal scales associated with collective phenomena. Continuum phase-field approaches, on the other hand, provide an efficient mesoscopic description of liquid--liquid phase separation, accounting for chemical interactions, interfacial tension, and wetting phenomena \cite{weber2018physics, julicher2024droplet}. In particular, the Flory--Huggins free energy of mixing, combined with interfacial gradient energies, provides a natural thermodynamic framework for describing phase separation in multicomponent fluids \cite{flory1942thermodynamics, huggins1941solutions, cahn1958free, liu2025predicting}. By coupling this thermodynamic description to a mechanical model of the filament, one can capture the feedback between filament conformation and local fluid composition without explicitly resolving molecular-scale interactions. However, the coupling between filament torsion and the phase behavior of the surrounding fluid remains relatively unexplored within such continuum frameworks.

To address this gap, we develop a minimal continuum framework that couples a twistable elastic rod subject to torsional constraints to a multicomponent fluid described by Flory--Huggins mixing thermodynamics and interfacial gradient energies. This work serves as a methodological companion to Ref.~\cite{liu2026supercoiling}, which focuses on the physical mechanism and kinetics of supercoiling-driven DNA--protein co-condensation. The remainder of this paper is organized as follows. In Sec.~\ref{Sec:Methodology}, we present the theoretical formulation and numerical implementation of our model, beginning with the construction and discretization of the filament elastic energy (Sec.~\ref{Sec:Elastic}). We then introduce an efficient Bishop-frame method for evaluating torsional forces under linking-number constraints (Sec.~\ref{Sec:Torsion}). Subsequently, the one-dimensional filament is mapped onto a three-dimensional volume-fraction field, coupling its overdamped Langevin dynamics to the Cahn--Hilliard evolution of the surrounding fluid (Sec.~\ref{Sec:Solution}). In Sec.~\ref{Sec:Results}, we first investigate filament wetting and capillary interactions in homogeneous (Sec.~\ref{Sec:homo}) and phase-separated (Sec.~\ref{Sec:PhaseSeparated}) environments. We then validate our elastic formulation against the classical Michell buckling instability of a closed elastic ring (Sec.~\ref{Sec:Instability}). Finally, we investigate the coupled elastocapillary behavior across varying supercoiling densities and protein concentrations, demonstrating how their interplay influences DNA compaction and DNA--protein co-condensation (Sec.~\ref{Sec:ElastoCapillary}). We conclude with a summary of our findings and a discussion of potential applications and extensions of the framework in Sec.~\ref{Sec:Conclusions}.

\section{Methodology} \label{Sec:Methodology}

\subsection{Minimal Elastic Free Energy of a Twistable Filament} \label{Sec:Elastic}

Starting from a continuum description, we model the filament as a stretchable, bendable, and twistable elastic rod. The elastic energy is given by
\begin{align} \label{Eq:E_el}
    E_{\rm el} =
    \int {\rm d}s
    \left[
    \frac{EA}{2} \left(
    \left|
    \frac{\partial \mathbf r}{\partial s}
    \right|
    - 1 \right)^2
    +
    \frac{EI}{2} \left(
    \frac{\partial^2 \mathbf r}{\partial s^2}
    \right)^2
    \right. \notag
    \\
    \left.
    +
    \frac{GJ}{2} \left(
    \frac{\partial \Delta \varphi}{\partial s}
    \right)^2
    \right],
\end{align}
where $s$ is the reference arc-length parameter and $\mathbf r(s)$ denotes the three-dimensional centerline of the rod, while $\Delta\varphi$ denotes the excess twist angle relative to the intrinsic twist of the rod. Although a stretching term is retained, the stretching rigidity $EA$ is taken to be large so that $|\partial_s \mathbf r|\approx 1$ throughout, rendering the rod effectively inextensible. In this limit, $s$ coincides with the physical arc length, and we therefore neglect corrections due to finite extensibility in the bending and twisting terms. The elastic response is characterized by the stretching, bending, and twisting rigidities $EA$, $EI$, and $GJ$, respectively, where $E$ and $G$ are the Young's modulus and shear modulus, respectively, and $A$, $I$, and $J$ denote the cross-sectional area, second moment of area, and polar moment of area, respectively. Throughout this work, we assume a cylindrical, naturally straight rod with isotropic bending. We also neglect direct twist--stretch coupling \cite{gore2006dna}, treating axial stretching and twisting as independent contributions to the elastic energy. In the limit of large stretching rigidity, our model approaches the classical inextensible and unshearable Kirchhoff rod framework \cite{vologodskii1994conformational, bergou2008discrete}. For a circular cross section of radius $R$, the corresponding geometrical parameters are $A=\pi R^2$, $I=\pi R^4/4$, and $J=\pi R^4/2$. For DNA, the stretching rigidity is $EA\approx 500\,k_{\rm B}T\,\mathrm{nm}^{-1}$ \cite{marko1995stretching}; it is convenient to introduce the bending and twisting persistence lengths $\ell_{\rm pb}=EI/(k_{\rm B}T)\approx 50\,\mathrm{nm}$ and $\ell_{\rm pt}=GJ/(k_{\rm B}T)\approx 75\,\mathrm{nm}$ \cite{marko1995statistical}, where $k_{\rm B}$ is the Boltzmann constant and $T$ is the temperature.

For the twisting term in Eq.~(\ref{Eq:E_el}), we allow the rod to possess an intrinsic twist, as in double-stranded DNA in its relaxed state. The local twist angle $\varphi(s)$, measured relative to a twist-free reference frame, can be decomposed into an intrinsic contribution $\varphi_0(s)$ and an excess twist angle $\Delta\varphi(s)$, given by
\begin{align}
    \varphi(s) = \varphi_0(s) + \Delta\varphi(s)
    = \frac{2\pi s}{h} + \Delta\varphi(s),
\end{align}
where for DNA $h \approx 3.4\,\mathrm{nm}$ is the relaxed helical pitch. The total twist, which measures the accumulated rotation of the material frame about the filament centerline, is defined as
\begin{align}
    \mathrm{Tw}
    =
    \int \frac{\mathrm{d}s}{2\pi}
    \frac{\partial \varphi}{\partial s}
    =
    \frac{L}{h}
    +
    \int \frac{\mathrm{d}s}{2\pi}
    \frac{\partial \Delta\varphi}{\partial s}
    \equiv
    \mathrm{Tw}_0 + \Delta\mathrm{Tw},
\end{align}
where $L$ is the contour length, $\mathrm{Tw}_0 = L/h$ is the intrinsic twist, and $\Delta\mathrm{Tw}$ denotes the excess twist.

The excess twist angle can be decomposed into a uniform contribution and a fluctuating component,
\begin{align}
    \Delta\varphi(s)
    = \frac{2\pi\Delta\mathrm{Tw}}{L}s
    + \delta\varphi(s),
\end{align}
where $\delta\varphi(L)=\delta\varphi(0)$. The twisting energy can then be written as
\begin{align}
    \frac{E_{\rm twist}}{k_{\rm B}T}
    &=
    \frac{\ell_{\rm pt}}{2}
    \int \mathrm{d}s
    \left(
    \frac{\partial \Delta\varphi}{\partial s}
    \right)^2
    \notag\\
    &=
    \frac{\ell_{\rm pt}(2\pi\Delta\mathrm{Tw})^2}{2L}
    +
    \frac{\ell_{\rm pt}L}{2}
    \sum_{k\neq 0}
    k^2 \bigl|\delta\widetilde{\varphi}(k)\bigr|^2.
\end{align}
Here, $\delta\widetilde{\varphi}(k)
=L^{-1}\int_0^L \mathrm{d}s\,
\delta\varphi(s)e^{-iks}$ denotes the Fourier modes of the twist fluctuations, with $k=2\pi n/L$ ($n\in\mathbb Z$). Since the nonzero modes enter quadratically, they can be integrated out to obtain an effective free energy, given by
\begin{align} \label{Eq:F_twist}
    \frac{F_{\rm twist}}{k_{\rm B}T}
    &=
    -\ln
    \int_{k\neq 0}
    \mathcal{D}[\delta\widetilde{\varphi}(k)]
    \exp\left(-\frac{E_{\rm twist}}{k_{\rm B}T}\right)
    \notag\\&=
    \frac{\ell_{\rm pt}(2\pi\Delta\mathrm{Tw})^2}{2L}
    + \mathrm{const.},
\end{align}
where $\mathcal{D}[\delta\widetilde{\varphi}(k)]$ denotes the functional integration measure over the twist configurations, and the constant arises from Gaussian integration over the fluctuating twist modes. While the fluctuation field is assumed to be periodic for a closed filament, the result can be extended to other boundary conditions. For instance, for a filament with fixed-end twist angles, the fluctuation field can be expanded in sine modes. Because the twisting energy is quadratic, these modes likewise decouple and can be integrated out. Consequently, for a fixed total excess twist, contour length, and constant torsional rigidity, integrating out the nonzero modes contributes only an additive constant to the effective free energy.

For macroscopic rods, torsional deformations propagate as elastic waves with velocity $v_{\rm twist}=\sqrt{G/\rho}$, where $\rho$ is the material density. In contrast, transverse bending deformations obey the Euler--Bernoulli beam equation \cite{bauchau2009euler} and propagate much more slowly, with a characteristic velocity $v_{\rm bend}\sim\sqrt{E/\rho}\,(R/\lambda_{\rm bend}) \sim\sqrt{G/\rho}\,(R/\lambda_{\rm bend})$ for wavelength $\lambda_{\rm bend}$, which is parametrically smaller than $v_{\rm twist}$ when $\lambda_{\rm bend}\gg R$. This separation of characteristic time scales motivates a quasistatic treatment of the torsional degrees of freedom, in which the twist distribution is assumed to equilibrate rapidly relative to the filament conformation \cite{bergou2008discrete}. 
For the isotropic, naturally straight rods considered here, the quasistatic approximation allows the nonzero twist modes to be eliminated, yielding a uniform excess-twist density and the effective free energy in Eq.~(\ref{Eq:F_twist}) \cite{bergou2008discrete}.

Combining these considerations, the elastic free energy for both DNA and macroscopic fibers can be written as
\begin{align} \label{Eq:F_el}
    \frac{F_{\rm el}}{k_{\rm B}T} =
    \int {\rm d}s
    \left[
    \frac{k_{\rm s}}{2} \left(
    \left|
    \frac{\partial \mathbf r}{\partial s}
    \right|
    - 1 \right)^2
    +
    \frac{\ell_{\rm pb}}{2} \left(
    \frac{\partial^2 \mathbf r}{\partial s^2}
    \right)^2
    \right]
    \notag\\+
    \frac{\ell_{\rm pt}\left(2\pi\Delta{\rm Tw}\right)^2}{2L},
\end{align}
where $k_{\rm s}\equiv EA/(k_{\rm B}T)$ denotes the stretching modulus in thermal units, and the additive constant arising from integrating out twist fluctuations [Eq.~(\ref{Eq:F_twist})] has been omitted. For macroscopic rods, $\ell_{\rm pb}$ and $\ell_{\rm pt}$ should be understood as elastic length scales defined by $\ell_{\rm pb}=EI/(k_{\rm B}T)$ and $\ell_{\rm pt}=GJ/(k_{\rm B}T)$; although thermal fluctuations are negligible in this regime, this notation provides a unified representation of elastic moduli.

To simulate the dynamics numerically, we discretize the filament into $N$ segments of equilibrium length $a$, with $N$ beads for a closed filament and $N+1$ beads for an open filament. The reference contour length is thus given by $L=Na$. The discrete elastic energy corresponding to the semi-flexible polymer model is given by
\begin{subequations}
\begin{align}
    \frac{E_{\rm stretch}}{k_{\rm B}T} &= \sum_{i}
    \frac{k_{\rm s}}{2a}
    \left(
    \left| \mathbf r_{i+1}
    - \mathbf r_{i}
    \right| - a
    \right)^2, \label{Eq:E_stretch}
    \\
    \frac{E_{\rm bend}}{k_{\rm B}T} &= \sum_{i}
    \frac{\ell_{\rm pb}}{a}
    \left(
    1 - \hat{\mathbf t}_i \cdot \hat{\mathbf t}_{i-1}
    \right),
\end{align}
\end{subequations}
where $\mathbf r_i$ represents the position of the $i$-th monomer, and we define the bond vector connecting monomer $i$ to $i+1$ as $\mathbf t_{i} \equiv \mathbf r_{i+1} - \mathbf r_{i}$, with magnitude $|\mathbf t_{i}|$ and unit direction $\hat{\mathbf t}_{i} = \mathbf t_{i}/|\mathbf t_{i}|$. The bending energy is defined via the cosine of the angle $\theta_i$ between adjacent bonds, where $\cos \theta_i = \hat{\mathbf t}_i \cdot \hat{\mathbf t}_{i-1}$.

The resulting forces on the $i$-th monomer, $\mathbf f_i = -\nabla_{\mathbf r_i} E$, are straightforward to derive. The stretching force is given by the tension difference between adjacent bonds,
\begin{align}
    \frac{\mathbf f_{i, \rm stretch}}{k_{\rm B}T} &=
    \frac{k_{\rm s}}{a}
    \left[
    \mathbf t_i
    \left(
    1 - \frac{a}{|\mathbf t_i|}
    \right)
    -
    \mathbf t_{i-1}
    \left(
    1 - \frac{a}{|\mathbf t_{i-1}|}
    \right)
    \right].
\end{align}
The bending force arises from the variation of the bond angles at $i-1$, $i$, and $i+1$. It takes the form
\begin{align}
    \frac{\mathbf f_{i,\rm bend}}{k_{\rm B}T} =
    \frac{\ell_{\rm pb}}{a}
    \left[
    \frac{
    (\cos \theta_{i+1} + \cos \theta_{i})
    \hat {\mathbf t}_{i}
    -\hat {\mathbf t}_{i+1} -\hat {\mathbf t}_{i-1}
    }{|\mathbf t_i|}
    \right.\notag\\
    \left.
    -
    \frac{
    (\cos \theta_{i}  + \cos \theta_{i-1})
    \hat {\mathbf t}_{i-1}
    - \hat {\mathbf t}_{i} - \hat {\mathbf t}_{i-2}
    }{|\mathbf t_{i-1}|}
    \right].
\end{align}
These standard discretized forces account for the local stretching and bending of the filament. However, the twisting energy depends on the global linking-number constraint, requiring a nonlocal treatment of the resulting forces. We address the calculation of forces arising from the twisting energy in the following subsection.

\subsection{Theory of Torsion} \label{Sec:Torsion}

\begin{figure}[!t]
	\centering
	\includegraphics[width=1\linewidth]{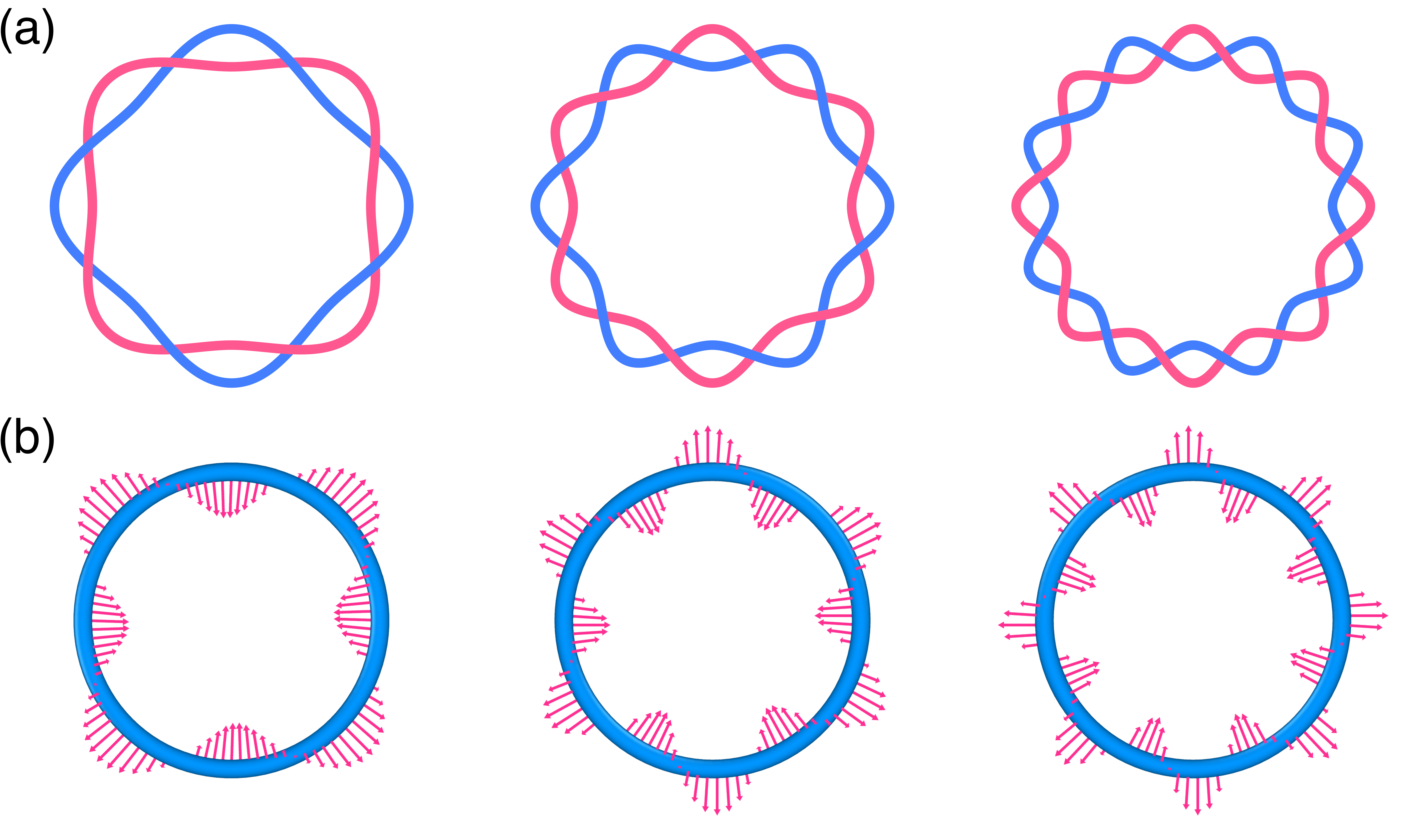}
	\caption{
    Schematic comparison of the linking number in (a) double-stranded DNA and (b) continuum elastic rod models. The examples correspond to linking numbers ${\rm Lk} = 4$, $6$, and $8$ (left to right). In (b), the pink arrows represent the material frame attached to the rod's centerline. Since the centerlines lie entirely within a plane, the writhe vanishes (${\rm Wr}=0$); consequently, the topological linking number is stored entirely as twist, satisfying the relationship ${\rm Lk} = {\rm Tw}$.
    }
	\label{Fig:Lk}
\end{figure}

To derive the forces arising from the twisting potential, we first establish the topological framework governing the rod's deformation. For a closed loop of double-stranded DNA, the topology is characterized by the linking number (${\rm Lk}$), an integer representing the number of times the two strands of the double helix wrap around one another (Fig.~\ref{Fig:Lk}a). In the continuum rod model, ${\rm Lk}$ is defined for a filament formed by the centerline $\mathbf{r}(s)$ and a material frame vector (Fig.~\ref{Fig:Lk}b). Topological invariance implies that, in the absence of strand passage (phantom crossings), the linking number is a conserved quantity that remains invariant when the rod's geometry undergoes continuous deformation \cite{dennis2005geometry}. By allowing a prescribed mismatch of the material frame at the closure, we extend the conventional integer-valued linking number to a generalized linking measure that can take real values. This closure mismatch is held fixed during deformation, ensuring conservation of the generalized linking number in the absence of rod crossings.

For DNA, we define the relaxed reference linking number as ${\rm Lk}_0=L/h$, determined by its length $L$ and helical pitch $h$. The degree of supercoiling is thus quantified by the excess linking number $\Delta {\rm Lk} = {\rm Lk} - {\rm Lk}_0$, with the supercoiling density defined as $\sigma \equiv \Delta {\rm Lk} / {\rm Lk}_0$ \cite{vologodskii1994conformational}. While DNA chirality leads to distinct biological responses for positive ($\sigma>0$) versus negative ($\sigma<0$) supercoiling, our minimal model neglects chirality-dependent interactions and treats the two signs symmetrically under spatial reflection. The geometric manifestation of the topological constraint is described by the C\u{a}lug\u{a}reanu-White-Fuller theorem \cite{dennis2005geometry}, which relates the linking number to the twist (${\rm Tw}$) and writhe (${\rm Wr}$) of the filament:
\begin{subequations} \label{Eq:Lk}
\begin{align}
    {\rm Lk} &= {\rm Tw} + {\rm Wr}, \\
    \Delta {\rm Lk} &= \Delta {\rm Tw} + {\rm Wr},
\end{align}
\end{subequations}
where ${\rm Tw} = {\rm Tw}_0 + \Delta {\rm Tw}$ and we have used the relation ${\rm Lk}_0 = {\rm Tw}_0$. The writhe is a non-local geometric functional of the centerline, defined by the Gauss linking integral \cite{fuller1971writhing, fuller1978decomposition, de2005evaluating}:
\begin{align} \label{Eq:Wr_integral}
    {\rm Wr} = \frac{1}{4\pi} \iint
    {\rm d}s_1  {\rm d}s_2 
    \frac{\left[ \partial_{s_1} \mathbf r(s_1) \times \partial_{s_2} \mathbf r(s_2) \right] \cdot \left[\mathbf r(s_1) - \mathbf r(s_2)\right]}{|\mathbf r(s_1) - \mathbf r(s_2)|^3}.
\end{align}
Equations~(\ref{Eq:Lk}) reveal the coupling mechanism: since the elastic energy is quadratic in the excess twist $\Delta {\rm Tw}$, the system can lower its energy by converting excess twist into writhe, driving the formation of plectonemes. For open filaments, an analogous twist--writhe relation can be established under a prescribed closure convention and suitable boundary conditions. Specifically, we consider {\it rotationally clamped} boundary conditions in which the endpoint tangent vectors remain fixed and aligned, while the relative rotation of the material frames is constrained. The endpoint positions are allowed to vary, provided that a consistent virtual closure can be maintained without crossings between the filament and its closure throughout the deformation. Under these conditions, the generalized linking number remains conserved, allowing us to treat $\Delta{\rm Lk}$ as a fixed parameter and derive the topological forces for both open and closed geometries within a unified framework.

\begin{figure*}[!t]
	\centering
	\includegraphics[width=1\linewidth]{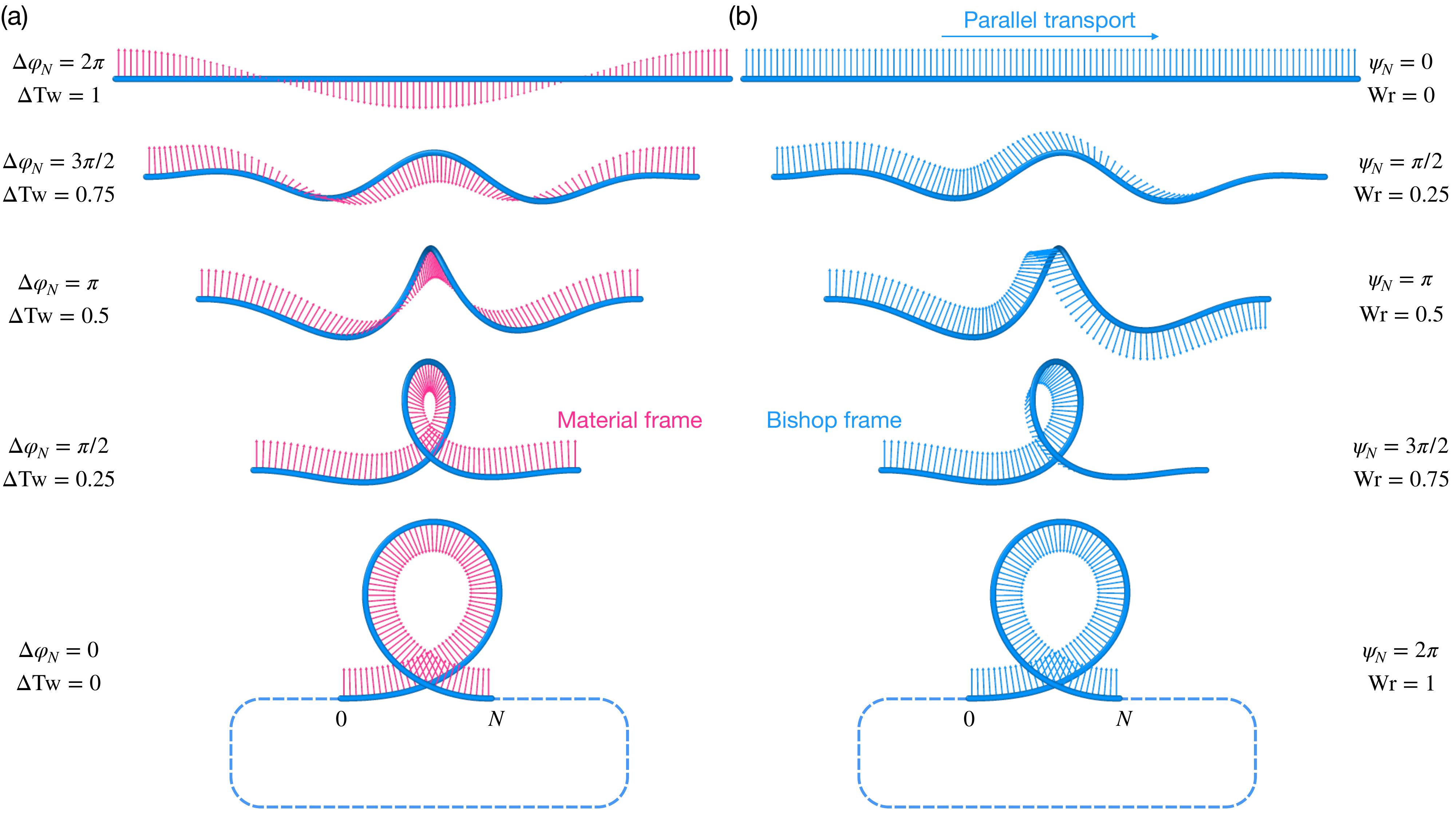}
	\caption{
    Schematic evolution of (a) the material frame (pink) and (b) the Bishop frame (blue) on a continuum elastic rod undergoing deformation. The rod transitions from a straight, twisted state (top) to a coiled state (bottom). For simplicity, the schematic assumes zero intrinsic twist, so the accumulated rotation of the material frame relative to the Bishop frame equals the excess twist angle $\Delta\varphi_N=2\pi\Delta{\rm Tw}$. To rigorously define the writhe ${\rm Wr}$ for the open-ended geometry, the ends are closed by an imaginary curve (dashed line). Under the prescribed rotationally clamped boundary conditions and a consistent virtual closure, changes in writhe can be obtained from the terminal Bishop-frame rotation, according to $\delta{\rm Wr}=\delta\psi_N/(2\pi)$.
    }
	\label{Fig:frame}
\end{figure*}

To calculate the twist-generated force on each monomer, we map the twist distribution onto a discretized chain of $N$ segments (with $N$ vertices for a closed loop or $N+1$ for an open filament). Consistent with the effective free energy and the quasistatic assumption discussed in Sec.~\ref{Sec:Elastic}, the internal twist degrees of freedom can be replaced by a uniform twist density that minimizes the energy. Consequently, the twisting free energy can be expressed equivalently in terms of the global end-to-end twist angle or as a sum over discrete segments:
\begin{align} \label{Eq:F_twist_discrete}
    \frac{F_{\rm twist}}{k_{\rm B}T}
    =\frac{
    \ell_{\rm pt}(\Delta\varphi_N 
    - \Delta\varphi_0)^2
    }{2L}
    =\sum_{i=1}^N
    \frac{\ell_{\rm pt}}{2a}
    \left(
    \Delta\varphi_{i} - \Delta\varphi_{i-1}
    \right)^2,
\end{align}
where $\Delta\varphi_i$ denotes the accumulated twist angle at the $i$-th monomer. We set $\Delta\varphi_0 \equiv 0$ without loss of generality, as the energy depends strictly on the relative rotation between segments. The intermediate angles follow the linear profile $\Delta\varphi_i = (i/N)\Delta\varphi_N$ dictated by the uniform density. For a closed loop, where the indices $0$ and $N$ correspond to the same physical monomer, $\Delta\varphi_N$ represents the total twist accumulated after one full traversal. For an open filament, it represents the relative twist at the boundary. Since the energy depends solely on the total excess twist $\Delta {\rm Tw} = \Delta\varphi_N / 2\pi$, the force on the $i$-th monomer arises entirely from the variation of this global constraint. Applying the chain rule:
\begin{align} \label{Eq:f_twist}
    \frac{\mathbf f_{i, {\rm twist}}}{k_{\rm B}T}
    =-\frac{\partial F_{\rm twist}/(k_{\rm B}T)}{\partial \mathbf r_i}
    =-\frac{\partial F_{\rm twist}/(k_{\rm B}T)}{\partial \Delta\varphi_{N}}
    \cdot\frac{\partial \Delta\varphi_{N}}{\partial \mathbf r_i}.
\end{align}
Using the C\u{a}lug\u{a}reanu-White-Fuller theorem [$\Delta\varphi_N = 2\pi(\Delta{\rm Lk} - {\rm Wr})$] and treating the linking number $\Delta{\rm Lk}$ as a conserved constant, the two factors become:
\begin{subequations}
\begin{align}
    &\frac{\partial F_{\rm twist}/(k_{\rm B}T)}{\partial \Delta \varphi_{N}}
    =\frac{\ell_{\rm pt} \Delta\varphi_N}{L}=\frac{2\pi\ell_{\rm pt} (\Delta {\rm Lk} - {\rm Wr})}{L}, \label{Eq:torque}
    \\
    &\quad\ \frac{\partial \Delta\varphi_{N}}{\partial \mathbf r_i}
    =\frac{\partial \left[ 2\pi(\Delta {\rm Lk} - {\rm Wr}) \right]}{\partial \mathbf r_i}
    =- 2\pi \cdot \frac{\partial {\rm Wr}}{\partial \mathbf r_i}.
\end{align}
\end{subequations}
The first factor represents the internal torsional moment of the filament, normalized by $k_{\rm B}T$, while the second factor is proportional to the writhe gradient, $\nabla_{\mathbf r_i} {\rm Wr}$, which describes the geometric sensitivity of the writhe to the displacement of a specific monomer. This gradient translates the internal torsional moment into a force on each monomer, driving the filament to reconfigure its geometry to relieve torsional stress. Based on the analytical derivation in Refs.~\cite{de2005evaluating, bergou2008discrete}, the writhe gradient is given by:
\begin{align} \label{Eq:nablaWr}
    2\pi \cdot \frac{\partial {\rm Wr}}{\partial \mathbf r_i}
    =
    -\frac{1}{|\mathbf t_{i-1}|}
    \left(
    \frac{\hat{\mathbf t}_{i-2} \times \hat{\mathbf t}_{i-1}}{1+\hat{\mathbf t}_{i-2} \cdot \hat{\mathbf t}_{i-1}}
    +
    \frac{\hat{\mathbf t}_{i-1} \times \hat{\mathbf t}_{i}}{1+\hat{\mathbf t}_{i-1} \cdot \hat{\mathbf t}_{i}}
    \right)
    \notag\\+
    \frac{1}{|\mathbf t_{i}|}
    \left(
    \frac{\hat{\mathbf t}_{i-1} \times \hat{\mathbf t}_{i}}{1+\hat{\mathbf t}_{i-1} \cdot \hat{\mathbf t}_{i}}
    +
    \frac{\hat{\mathbf t}_{i} \times \hat{\mathbf t}_{i+1}}{1+\hat{\mathbf t}_{i} \cdot \hat{\mathbf t}_{i+1}}
    \right).
\end{align}
While Eqs.~(\ref{Eq:f_twist}--\ref{Eq:nablaWr}) provide the explicit form of the twist-generated force, evaluating the scalar writhe ${\rm Wr}$ required to determine the internal torsional moment [Eq.~(\ref{Eq:torque})] remains a challenge. Using the standard integral definition [Eq.~(\ref{Eq:Wr_integral})] at every simulation step is computationally prohibitive, as it scales as $O(N^2)$. To circumvent this bottleneck, it is convenient to introduce the Bishop frame (or parallel transport frame), denoted $\hat{\mathbf B}(s)$ or $\hat{\mathbf B}_i$, alongside the material frame \cite{bergou2008discrete}. As illustrated in Fig.~\ref{Fig:frame}, the Bishop frame consists of vectors perpendicular to the filament backbone and is generated by parallel transport, defined as:
\begin{subequations}
\begin{align}
    \partial_s \hat{\mathbf B} =&\
    (\hat{\mathbf t} \times \partial_s \hat{\mathbf t})
    \times \hat{\mathbf B},
    \\
    \hat{\mathbf B}_i =&\
    (\hat{\mathbf t}_{i-1} \cdot \hat{\mathbf t}_{i})
    \hat{\mathbf B}_{i-1}
    +
    (\hat{\mathbf t}_{i-1} \times \hat{\mathbf t}_{i})\times \hat{\mathbf B}_{i-1}
    \notag\\
    &\ +
    \frac{[(\hat{\mathbf t}_{i-1} \times \hat{\mathbf t}_{i}) \cdot \hat{\mathbf B}_{i-1}]
    (\hat{\mathbf t}_{i-1} \times \hat{\mathbf t}_{i})
    }{1 + \hat{\mathbf t}_{i-1} \cdot \hat{\mathbf t}_{i}}
    .
\end{align}
\end{subequations}
By definition, parallel transport ensures that adjacent Bishop vectors exhibit zero discrete twist along the filament, effectively creating a twist-free reference frame. As shown in Fig.~\ref{Fig:frame}, the local twist exerted on the filament is captured by the angular difference between the material frame and this Bishop frame. Recalling the relationship $\Delta{\rm Tw}=\Delta{\rm Lk}-{\rm Wr}$, we can interpret the material frame as encoding the physical strand topology (related to the linking number), while the Bishop frame isolates the geometric contribution of the backbone that reveals the writhe. This framework can accommodate both closed and open-ended geometries, with the latter requiring an appropriate closure convention to define the writhe. For a closed polymer, the initial and final tangent vectors coincide, so the corresponding Bishop vectors lie in the same plane perpendicular to the common tangent. Parallel transport around the closed loop generally results in a net rotation of the Bishop vector within this plane. This rotation is characterized by the holonomy angle $\Psi = \psi_N - \psi_0$, where $\psi_0$ and $\psi_N$ denote the orientations of the initial and final Bishop vectors measured relative to the same reference direction in this plane. The change in writhe is then related to the variation of the holonomy angle by $\delta{\rm Wr} = \delta\Psi/(2\pi)$ \cite{bergou2008discrete}. For open-ended filaments, we define the writhe using a prescribed virtual closure connecting the two ends (Fig.~\ref{Fig:frame}). Under the rotationally clamped boundary conditions considered here, the endpoint tangents remain fixed and aligned, allowing changes in writhe to be obtained directly from the terminal Bishop-frame rotation, $\delta{\rm Wr} = \delta\psi_N/(2\pi)$, where $\delta\psi_0\equiv0$ by definition. 
In practice, we initialize the filament from a planar reference configuration with ${\rm Wr}=0$. During the simulation, the writhe is computed by integrating the changes in the Bishop-frame holonomy relative to the initial configuration. This procedure allows the writhe to be evaluated in $O(N)$ operations without repeatedly computing the nonlocal Gauss integral.

\subsection{Interactions with Solution} \label{Sec:Solution}

\begin{figure}[!b]
	\centering
	\includegraphics[width=1\linewidth]{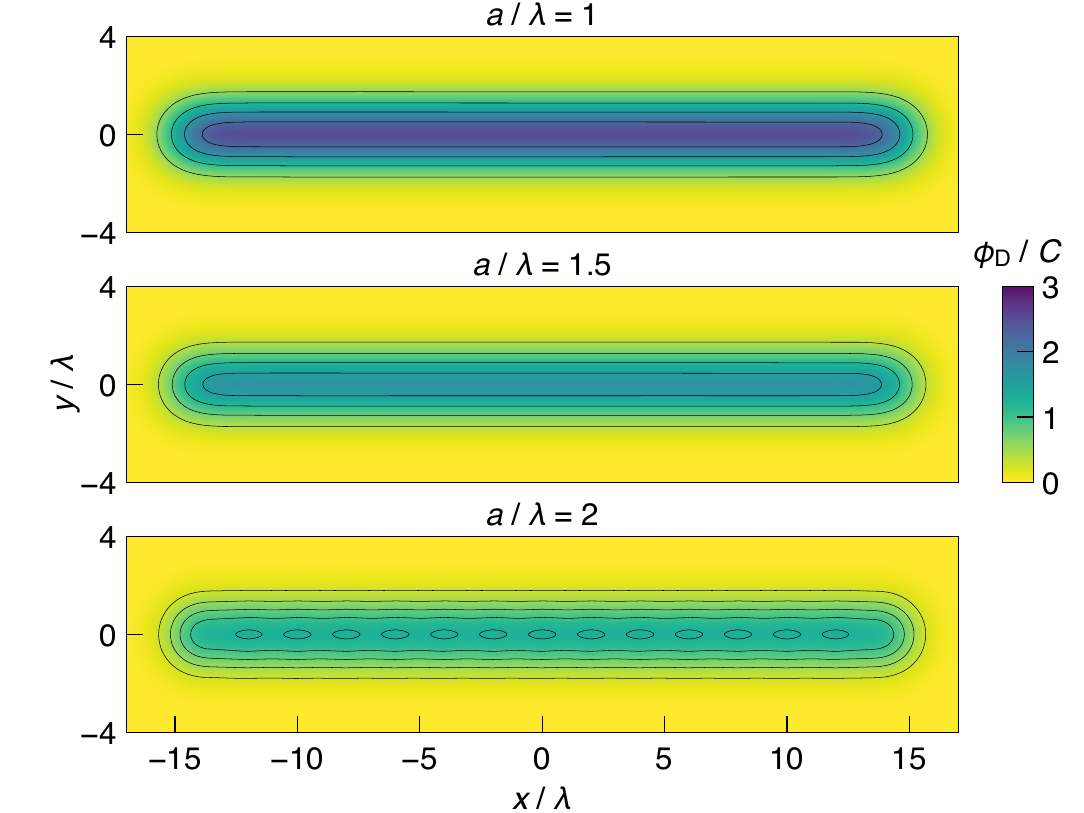}
	\caption{
    Two-dimensional slices of the three-dimensional filament volume-fraction field, normalized as $\phi_{\rm D}/C$ [see Eqs.~(\ref{Eq:phiD}) and (\ref{Eq:kernel})], taken in a plane containing the filament axis for different ratios of the equilibrium bond length $a$ to the Gaussian kernel radius $\lambda$. When $a/\lambda = 1$ (top) and 1.5 (middle), the overlapping kernels produce a smooth, uniform cylindrical core. At $a/\lambda = 2$ (bottom), the spatial overlap is insufficient, resulting in pronounced periodic corrugations that break the continuum rod approximation.
    }
	\label{Fig:Gaussian}
\end{figure}

Having defined the elastic energy of the filament, we now couple the discrete rod to a surrounding solution, represented by continuum concentration fields. To bridge the discrete and continuum representations, we map the one-dimensional filament (DNA) onto a three-dimensional volume-fraction field $\phi_{\rm D}$ following Ref.~\cite{zhao2025condensate},
\begin{align} \label{Eq:phiD}
    \phi_{\rm D}(\mathbf x)
    = \sum_i K(\mathbf x-\mathbf r_i),
\end{align}
where $\mathbf x\in \mathbb R^3$ denotes the spatial coordinate, $\mathbf r_i$ is the position of the $i$-th discrete monomer, and $K$ is a Gaussian kernel defined as
\begin{align} \label{Eq:kernel}
    K(\mathbf x-\mathbf r_i)
    = C \exp\left(
    -\frac{|\mathbf x-\mathbf r_i|^2}{2\lambda^2}
    \right).
\end{align}
Here, $C$ determines the magnitude of the concentration profile, and $\lambda$ represents the characteristic radius of each Gaussian kernel. To ensure spatial continuity of the filament field, we set the kernel radius equal to the equilibrium bond length, i.e., $\lambda \equiv a$ (see Fig.~\ref{Fig:Gaussian} for the concentration field $\phi_{\rm D}$ at varying $a/\lambda$). 
To obtain a physically reasonable filament volume fraction, we set $C=0.25$, yielding a maximum $\phi_{\rm D}\approx0.627$ for an isolated straight filament with $\lambda=a$. Strong spatial overlap between distant filament segments may cause the local filament volume fraction to exceed unity, rendering the configuration incompatible with local incompressibility and nonnegative volume fractions.

To model the thermodynamic interactions governing phase behavior and filament wetting, we employ a multicomponent Cahn--Hilliard free energy functional with Flory--Huggins free energy of mixing \cite{flory1942thermodynamics, huggins1941solutions, cahn1958free}, given by
\begin{align} \label{Eq:FH}
    \frac{F_{\rm FH}}{\rho_0k_{\rm B}T}
    = \int {\rm d}^3\mathbf x
    \left[
    \sum_\alpha \frac{\phi_\alpha}{M_\alpha}\ln\phi_\alpha
    + \frac{1}{2}\sum_{\alpha,\beta}\chi_{\alpha\beta}\phi_\alpha\phi_\beta
    \right.\notag\\\left.
    - \frac{\lambda^2}{2}\sum_{\alpha,\beta}\chi_{\alpha\beta} \nabla\phi_\alpha\cdot\nabla\phi_\beta
    \right],
\end{align}
where $\rho_0$ is the lattice number density, $\phi_\alpha$ is the local volume fraction of component $\alpha$, and $M_\alpha$ is the number of lattice sites occupied by a single molecule of that component. The Flory interaction parameter $\chi_{\alpha\beta}$ characterizes the energetic affinity between components $\alpha$ and $\beta$, with positive values penalizing contacts between the two components and negative values favoring them. We take the interaction matrix to be symmetric, $\chi_{\alpha\beta}=\chi_{\beta\alpha}$, with vanishing diagonal elements, $\chi_{\alpha\alpha}=0$. The parameter $\lambda$ in the gradient penalty term sets a characteristic length scale controlling the interfacial width between phases; for simplicity, we constrain this to be equal to the kernel radius defined in Eq.~(\ref{Eq:kernel}). In this work, we consider a ternary system comprising the DNA filament (D), the constituent protein (P), and the background solvent (S), such that $\alpha\in\{{\rm D,\ P,\ S}\}$. Because DNA is a macromolecular polymer compared to the surrounding molecules, we treat its molecular weight as effectively infinite ($M_{\rm D} \to \infty$). For simplicity, we assign equal effective lattice volumes to the protein and solvent components, setting $M_{\rm P}=M_{\rm S}=1$. Assuming local incompressibility, the volume fractions must satisfy $\phi_{\rm S}=1-\phi_{\rm D}-\phi_{\rm P}$. Consequently, the solvent fraction is eliminated, leaving only the DNA and protein volume fractions as independent degrees of freedom. The exchange chemical potential densities for the independent fields, defined mathematically via the variational derivative of the free energy functional, are given by
\begin{align}
    \mu_\alpha \equiv \frac{\delta F_{\rm FH}}{\delta \phi_\alpha},
\end{align}
yielding the specific forms
\begin{subequations}
\begin{align}
    \frac{\mu_{\rm P}}{\rho_0k_{\rm B}T} \label{Eq:muP}
    =&\ 
    \ln\frac{\phi_{\rm P}}{\phi_{\rm S}}
    + \chi_{\rm PS}
    \left[
    1-2(1+\lambda^2\nabla^2)\phi_{\rm P}
    \right]
    \notag\\
    &+ (\chi_{\rm DP} - \chi_{\rm DS} - \chi_{\rm PS})
    (1+\lambda^2\nabla^2)\phi_{\rm D}
    ,
    \\
    \frac{\mu_{\rm D}}{\rho_0k_{\rm B}T}
    =&\ 
    -\ln\phi_{\rm S} - 1
    + \chi_{\rm DS}
    \left[
    1-2(1+\lambda^2\nabla^2)\phi_{\rm D}
    \right]
    \notag\\
    &+ (\chi_{\rm DP} - \chi_{\rm DS} - \chi_{\rm PS})
    (1+\lambda^2\nabla^2)\phi_{\rm P}.
\end{align}
\end{subequations}

The spatiotemporal evolution of the protein phase $\phi_{\rm P}$ is governed by the Cahn--Hilliard equation,
\begin{align} \label{Eq:PDE}
    \frac{\partial \phi_{\rm P}}{\partial t}
    &= \frac{D}{\rho_0k_{\rm B}T} \nabla^2 \mu_{\rm P},
\end{align}
where $t$ is time and $D$ is an effective diffusion coefficient. In contrast, the filament concentration field $\phi_{\rm D}$ does not evolve via a continuum diffusion equation; rather, it is strictly tied to its discrete geometric conformation $\{\mathbf r_i\}$ via Eq.~(\ref{Eq:phiD}). Therefore, to update the DNA configuration, the discrete monomers are relaxed concurrently via an overdamped Langevin equation,
\begin{align} \label{Eq:ODE}
    \frac{{\rm d} \mathbf r_i}{{\rm d} t}
    &= \frac{\mathbf f_i}{\zeta},
\end{align}
where $\mathbf f_i$ is the total force exerted on monomer $i$, and $\zeta$ is the solvent drag coefficient. Throughout the coupled simulations, we set $\zeta=100\,k_{\rm B}T/D$, where $D$ is the effective diffusion coefficient introduced in Eq.~(\ref{Eq:PDE}). In this minimal model, we neglect hydrodynamic flow and hydrodynamic interactions. The protein field evolves solely through diffusive transport, while the filament undergoes overdamped motion with local drag. We employ these simplified mobility models because our primary focus is on the interplay between elastic and capillary forces rather than on quantitatively resolving the relaxation kinetics. The total force on each monomer is a linear combination of the structural, thermodynamic, and stochastic contributions:
\begin{align}
    \mathbf f_i = \mathbf f_{i,\rm stretch} + \mathbf f_{i,\rm bend} + \mathbf f_{i,\rm twist} + \mathbf f_{i,\rm FH} + \mathbf f_{i,\rm stochastic},
\end{align}
The mechanical elastic terms were derived previously. The thermodynamic force exerted by the surrounding phase field is obtained from the derivative of the free energy with respect to the monomer position:
\begin{align}
    \mathbf f_{i, {\rm FH}} =
    -\frac{\partial F_{\rm FH}}{\partial \mathbf r_i}
    &=
    -\int {\rm d}^3\mathbf x \
    \frac{\delta F_{\rm FH}}{\delta \phi_{\rm D}}
    \frac{\partial \phi_{\rm D}}{\partial \mathbf r_i}
    \notag\\
    &=
    -\int {\rm d}^3\mathbf x \
    \mu_{\rm D}
    \frac{\partial K(\mathbf x-\mathbf r_i)}{\partial \mathbf r_i}
    \notag\\
    &=
    \int {\rm d}^3\mathbf x \
    \mu_{\rm D}
    \frac{\partial K(\mathbf x-\mathbf r_i)}{\partial \mathbf x}
    \notag\\
    &=
    -\int {\rm d}^3\mathbf x \
    \nabla\mu_{\rm D}
    K(\mathbf x-\mathbf r_i),
\end{align}
where the final line is obtained via integration by parts. Finally, to account for thermal fluctuations of the filament, we introduce a stochastic force satisfying the fluctuation--dissipation relation for the overdamped Langevin dynamics,
\begin{align}
    \mathbf f_{i,\rm stochastic} =
    \sqrt{2\zeta k_{\rm B}T }
    \, \boldsymbol \eta_i,
\end{align}
where $\boldsymbol{\eta}_i(t)$ is a three-dimensional Gaussian white-noise vector satisfying
\begin{align}
    \langle \boldsymbol{\eta}_i(t) \rangle &= \mathbf 0,\\
    \langle \boldsymbol{\eta}_i(t)\boldsymbol{\eta}_j^{\rm T}(t')\rangle
    &= \delta_{ij}\delta(t-t')\mathbf I.
\end{align}
Here, $\delta_{ij}$ is the Kronecker delta, $\delta(t-t')$ is the Dirac delta function, and $\mathbf I$ denotes the $3\times3$ identity matrix. Note that we treat the phase-field dynamics at a deterministic mean-field level, retaining thermal fluctuations only in the filament dynamics.

\section{Results} \label{Sec:Results}

Having established the theoretical framework, we apply our elastocapillary model to investigate the behavior of coupled filament--fluid systems. We first examine protein wetting and capillary interactions between filaments in both homogeneous and phase-separated environments. Next, we validate the elastic formulation by reproducing the classical Michell buckling instability of a closed elastic ring. Finally, we combine these mechanical and thermodynamic contributions to investigate the coupled elastocapillary behavior, demonstrating how the interplay between DNA supercoiling and protein concentration influences filament compaction and DNA--protein co-condensation.

\subsection{Wetting Behavior in Homogeneous Solutions} \label{Sec:homo}

\begin{figure}[!b]
	\centering
    \includegraphics[width=1\linewidth]{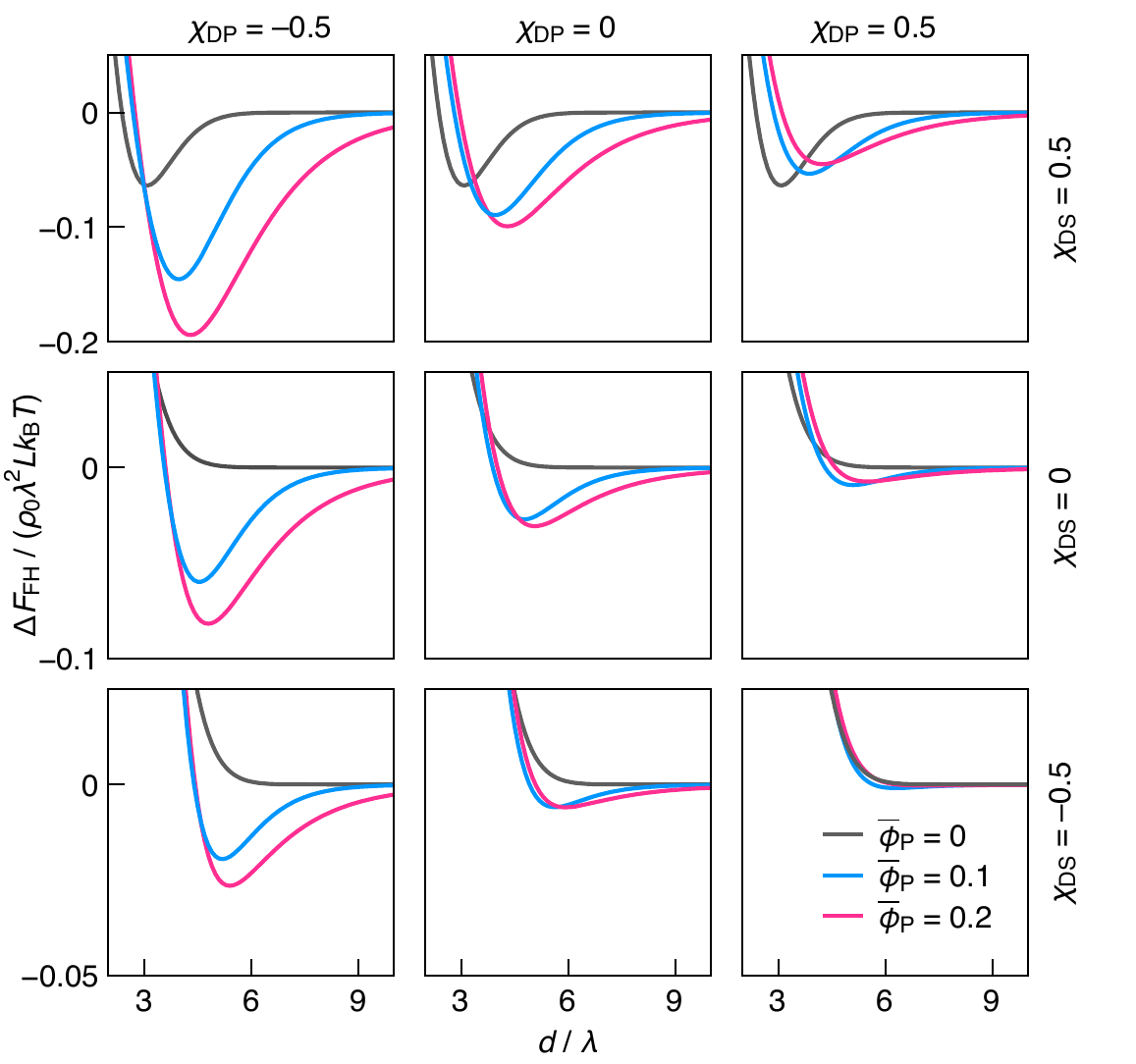}
    \caption{
    Flory--Huggins free energy for two parallel filaments. The shifted free energy normalized by the total contour length of the two filaments, $\Delta F_{\rm FH}/L$ (in units of $\rho_0\lambda^2 k_{\rm B}T$), is plotted as a function of the inter-filament separation $d$ (in units of $\lambda$), the far-field protein volume fraction $\overline\phi_{\rm P}\equiv\phi_{\rm P}(\mathbf x\to\infty)$, and the filament-specific Flory interaction parameters $\chi_{\rm DS}$ (rows) and $\chi_{\rm DP}$ (columns). The protein--solvent interaction parameter is fixed at $\chi_{\rm PS}=2.2$ for all cases. The free energy is shifted relative to the reference state of infinite separation, such that $\Delta F_{\rm FH}(d)\equiv F_{\rm FH}(d)-F_{\rm FH}(d\to\infty)$.
    }
	\label{Fig:capillary}
\end{figure}

We first consider homogeneous protein solutions below the threshold for bulk phase separation. For the Flory interaction parameter $\chi_{\rm PS}=2.2$, the protein--solvent mixture can coexist as a protein-dilute phase with $\phi_{\rm P}\approx0.249$ and a protein-dense phase with $\phi_{\rm P}\approx0.751$. The former defines the saturation volume fraction $\phi_{\rm P}^{\rm sat}\approx0.249$, below which the bulk solution remains homogeneous. We focus on this regime to investigate filament-mediated wetting and capillary interactions in the absence of bulk phase separation, motivated by DNA--protein co-condensation that can occur even when proteins alone do not phase-separate \cite{ryu2021bridging}. We introduce two parallel and infinitely long filaments into the solution. To isolate the protein wetting behavior and capillary interactions, we temporarily constrain the filaments to be rigid and straight, separated by a constant distance $d$. For each configuration, we equilibrate the system to determine the steady-state protein field. The resulting Flory--Huggins free energy per unit filament length as a function of the filament separation $d$ is presented in Fig.~\ref{Fig:capillary}. Here, we report the free energy relative to the reference state of two infinitely separated filaments, defining $\Delta F_{\rm FH}(d) \equiv F_{\rm FH}(d) - F_{\rm FH}(d\to\infty)$. In our analysis, we systematically vary both the far-field protein volume fraction, $\overline\phi_{\rm P} \equiv \phi_{\rm P}(\mathbf x\to\infty)$, and the Flory parameters governing the filament interactions, $\chi_{\rm DP}$ and $\chi_{\rm DS}$.

First, in the absence of protein [$\phi_{\rm P}(\mathbf x) \equiv 0$], the Flory parameter $\chi_{\rm DP}$ becomes irrelevant. As shown in Fig.~\ref{Fig:capillary}, the two filaments exhibit mutual repulsion when $\chi_{\rm DS} \le 0$. In this regime, solvent mixing entropy and, for $\chi_{\rm DS}<0$, favorable filament--solvent interactions promote filament solvation and separation. In contrast, positive $\chi_{\rm DS}$ penalizes filament--solvent contacts, favoring an effective attraction between the filaments that reduces their exposure to the surrounding solvent. Thus, $\chi_{\rm DS}$ controls the effective solvent affinity of the filament and the resulting inter-filament interactions.

\begin{figure}[!t]
	\centering
	\includegraphics[width=1\linewidth]{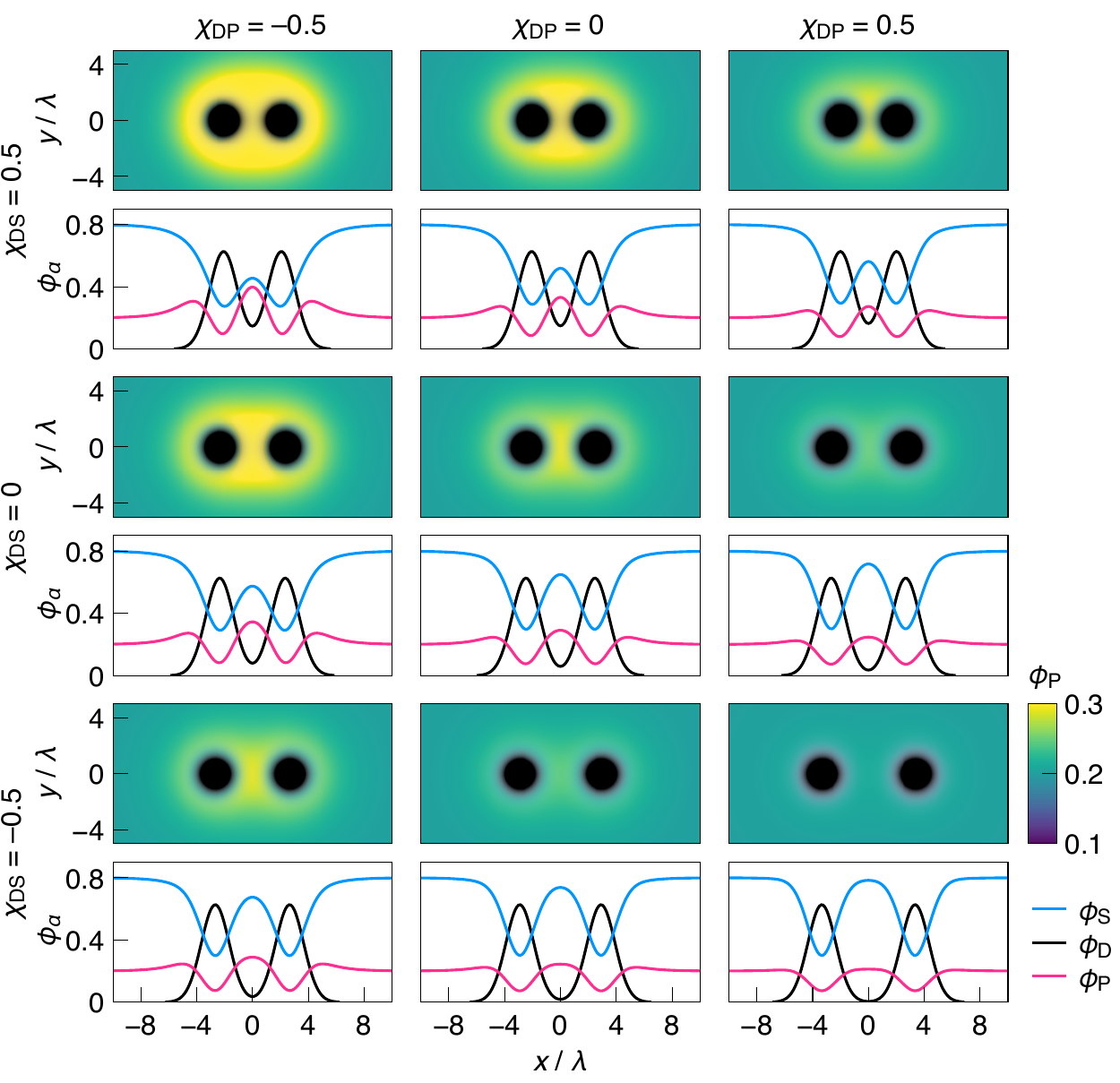}
    \caption{
    Cross-sectional profiles of protein wetting and capillary bridge formation. Two-dimensional cross sections of the three-dimensional filament--fluid model are shown for varying Flory parameters $\chi_{\rm DS}$ (rows) and $\chi_{\rm DP}$ (columns), with a fixed far-field protein volume fraction $\overline\phi_{\rm P}=0.2$ and protein--solvent interaction parameter $\chi_{\rm PS}=2.2$. For each parameter combination, the inter-filament distance corresponds to the minimum of the Flory--Huggins free energy shown in Fig.~\ref{Fig:capillary}. Within each grid cell, the upper panel shows the two-dimensional protein volume-fraction field $\phi_{\rm P}$ in the $x$--$y$ plane perpendicular to the filament axes, with spatial coordinates normalized by $\lambda$. The lower panel shows the corresponding one-dimensional volume-fraction profiles of the filament ($\phi_{\rm D}$), protein ($\phi_{\rm P}$), and solvent ($\phi_{\rm S}$) along the horizontal midline ($y=0$).
    }
	\label{Fig:profile_homo}
\end{figure}

Introducing protein into the system modifies the inter-filament interactions through protein wetting. Recall that larger values of the Flory interaction parameter $\chi_{\alpha\beta}$ make contacts between components $\alpha$ and $\beta$ energetically less favorable. We first consider the case where $\chi_{\rm DP}=0$, corresponding to the absence of a direct Flory--Huggins interaction penalty between the filament and protein. Even in this case, Fig.~\ref{Fig:capillary} shows that protein can induce an effective attraction between the filaments. Because $\chi_{\rm PS}=2.2$ makes protein--solvent contacts energetically unfavorable, protein can preferentially accumulate near the filaments, with the extent of wetting modulated by $\chi_{\rm DS}$. The resulting protein-rich layer promotes an effective attraction that brings the two filaments closer together. Decreasing $\chi_{\rm DP}$ further enhances this attraction by favoring filament--protein contacts. Conversely, increasing $\chi_{\rm DP}$ makes these contacts less favorable, weakening protein wetting and the resulting effective attraction between the filaments. Figure~\ref{Fig:profile_homo} presents the cross-sectional profiles of two filaments immersed in a homogeneous solution with a far-field protein volume fraction of $\overline\phi_{\rm P}=0.2$. Here, the inter-filament separation $d$ corresponds to the minimum of the Flory--Huggins free energy shown in Fig.~\ref{Fig:capillary}. Generally, protein wetting is most pronounced when a large $\chi_{\rm DS}$ is paired with a small $\chi_{\rm DP}$, resulting in a cohesive protein-rich layer that encapsulates the two filaments. For each configuration, the lower panels in Fig.~\ref{Fig:profile_homo} show the one-dimensional volume-fraction profiles of all three components along the symmetry axis ($y=0$). Notably, protein becomes highly enriched in the interstitial region between the filaments when wetting occurs, directly mediating the effective capillary attraction.

\subsection{Wetting Behavior in Phase-Separated Systems} \label{Sec:PhaseSeparated}

\begin{figure*}[!t]
	\centering
	\includegraphics[width=1\linewidth]{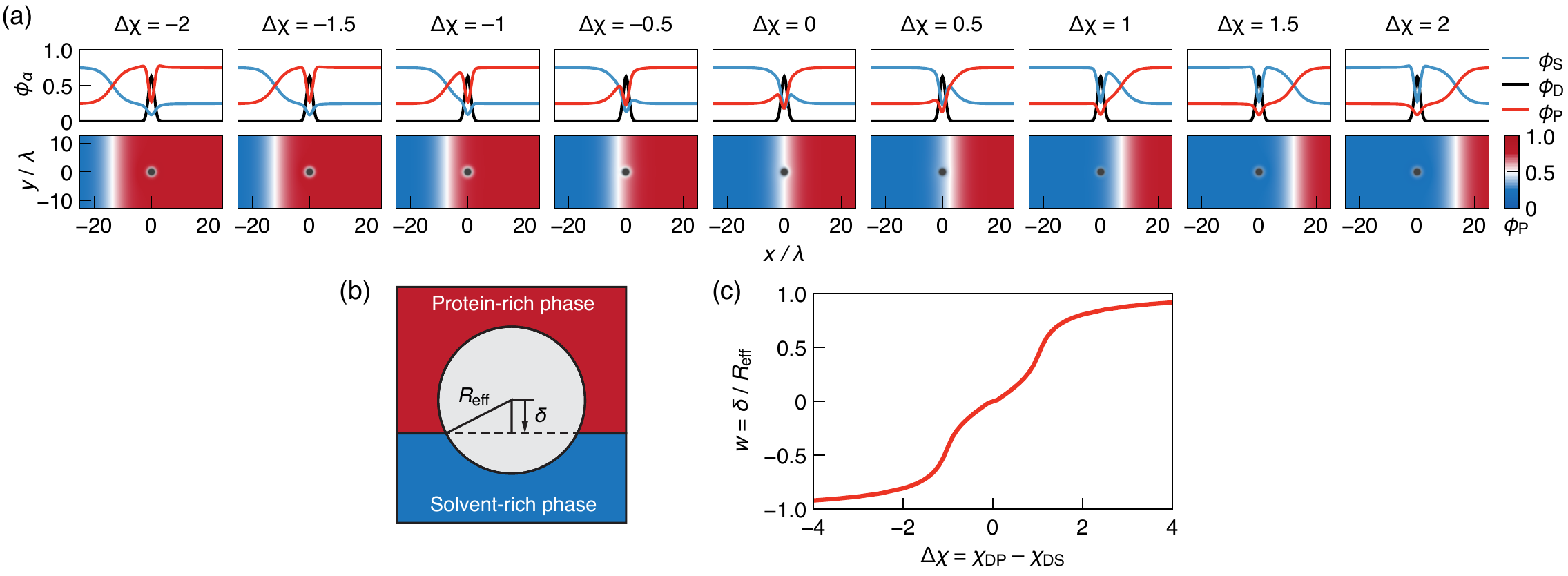}
    \caption{
    Wetting behavior of a single filament at a protein--solvent phase boundary.
    (a) Equilibrated volume-fraction profiles for a straight filament interacting with a protein--solvent interface, obtained from a three-dimensional simulation. The panels systematically vary the Flory parameter difference, $\Delta\chi \equiv \chi_{\rm DP} - \chi_{\rm DS}$. The top row displays the one-dimensional volume-fraction profiles ($\phi_\alpha$) along $y=0$, while the bottom row shows the corresponding two-dimensional cross-sectional heatmaps of the protein volume fraction ($\phi_{\rm P}$) in the $x$--$y$ plane perpendicular to the filament axis. In all simulations, the filament remains fixed while the protein--solvent interface is initialized to pass through its axis.
    (b) A classical wetting schematic modeling the filament as a cylinder with an effective radius $R_{\rm eff}$. The variable $\delta$ denotes the perpendicular displacement of the interface relative to the filament axis. The sign of $\delta$ is negative when the filament resides predominantly in the protein-rich phase and positive when in the solvent-rich phase.
    (c) The geometric dewettability parameter, defined as $w \equiv \delta/R_{\rm eff}$, plotted as a function of $\Delta\chi$. The protein--solvent interaction parameter is fixed at $\chi_{\rm PS}=2.2$ for all cases.
    }
	\label{Fig:1fiber_flat}
\end{figure*}

In this subsection, we consider systems where bulk phase separation is thermodynamically favored. For $\chi_{\rm PS}=2.2$, the DNA-free protein--solvent mixture has equilibrium coexistence compositions corresponding to a protein-dilute phase ($\phi_{\rm P}\approx0.249$) and a protein-rich phase ($\phi_{\rm P}\approx0.751$). These compositions are symmetric about $\phi_{\rm P}=1/2$ because the protein and solvent have equal effective molecular sizes ($M_{\rm P}=M_{\rm S}=1$), rendering the bulk mixing free energy invariant under the exchange of the two components. The resulting binodal boundaries delimit the composition range over which bulk phase separation is thermodynamically favored, i.e., $\tilde\phi_{\rm P}\in(\phi_{\rm P}^{\rm sat},1-\phi_{\rm P}^{\rm sat})$, where $\tilde\phi_{\rm P}\equiv\int\phi_{\rm P}\,{\rm d}^3\mathbf{x}\big/\int{\rm d}^3\mathbf{x}$ and $\phi_{\rm P}^{\rm sat}\approx0.249$. The resulting phases are separated by a diffuse interface. To investigate the wetting behavior, we consider a straight filament positioned at a planar protein--solvent interface. We keep the filament fixed while allowing the surrounding protein concentration field to relax to equilibrium, as shown in Fig.~\ref{Fig:1fiber_flat}a. The resulting wetting preference is governed by the relative affinity of the filament for protein and solvent, characterized by the difference in Flory interaction parameters, $\Delta\chi\equiv\chi_{\rm DP}-\chi_{\rm DS}$. This dependence becomes evident when recasting the Flory--Huggins free energy into the following form:
\begin{align} \label{Eq:FH'}
    \frac{F_{\rm FH}}{\rho_0k_{\rm B}T}
    = \int &{\rm d}^3\mathbf x
    \left[
    \phi_{\rm P}\ln\phi_{\rm P}
    + \phi_{\rm S}\ln\phi_{\rm S}
    \right. \notag\\
    &\left.+ \chi_{\rm PS} \phi_{\rm P} (1 - \phi_{\rm P})
    + \chi_{\rm DS} \phi_{\rm D} (1 - \phi_{\rm D})
    \right. \notag\\
    &\left.
    + (\chi_{\rm DP} - \chi_{\rm DS} - \chi_{\rm PS})
    \phi_{\rm P}\phi_{\rm D}
    \right. \notag \\
    &\left.
    + \lambda^2 \chi_{\rm PS} |\nabla\phi_{\rm P}|^2
    + \lambda^2 \chi_{\rm DS} |\nabla\phi_{\rm D}|^2
    \right. \notag\\
    &\left.
    - \lambda^2 (\chi_{\rm DP} - \chi_{\rm DS} - \chi_{\rm PS})
    \nabla\phi_{\rm P}\cdot\nabla\phi_{\rm D}
    \right].
\end{align}
Because the filament field $\phi_{\rm D}(\mathbf x)$ remains fixed during equilibration, the terms $\chi_{\rm DS}\phi_{\rm D}(1-\phi_{\rm D})$ and $\lambda^2\chi_{\rm DS}|\nabla\phi_{\rm D}|^2$ in Eq.~(\ref{Eq:FH'}) contribute only an additive constant to the free energy for a given filament configuration. Consequently, at fixed $\chi_{\rm PS}$, the wetting behavior depends on $\chi_{\rm DP}$ and $\chi_{\rm DS}$ only through their difference $\Delta\chi\equiv\chi_{\rm DP}-\chi_{\rm DS}$. This dependence is also directly reflected in the protein chemical potential, Eq.~(\ref{Eq:muP}).

\begin{figure}[!b]
	\centering
	\includegraphics[width=1\linewidth]{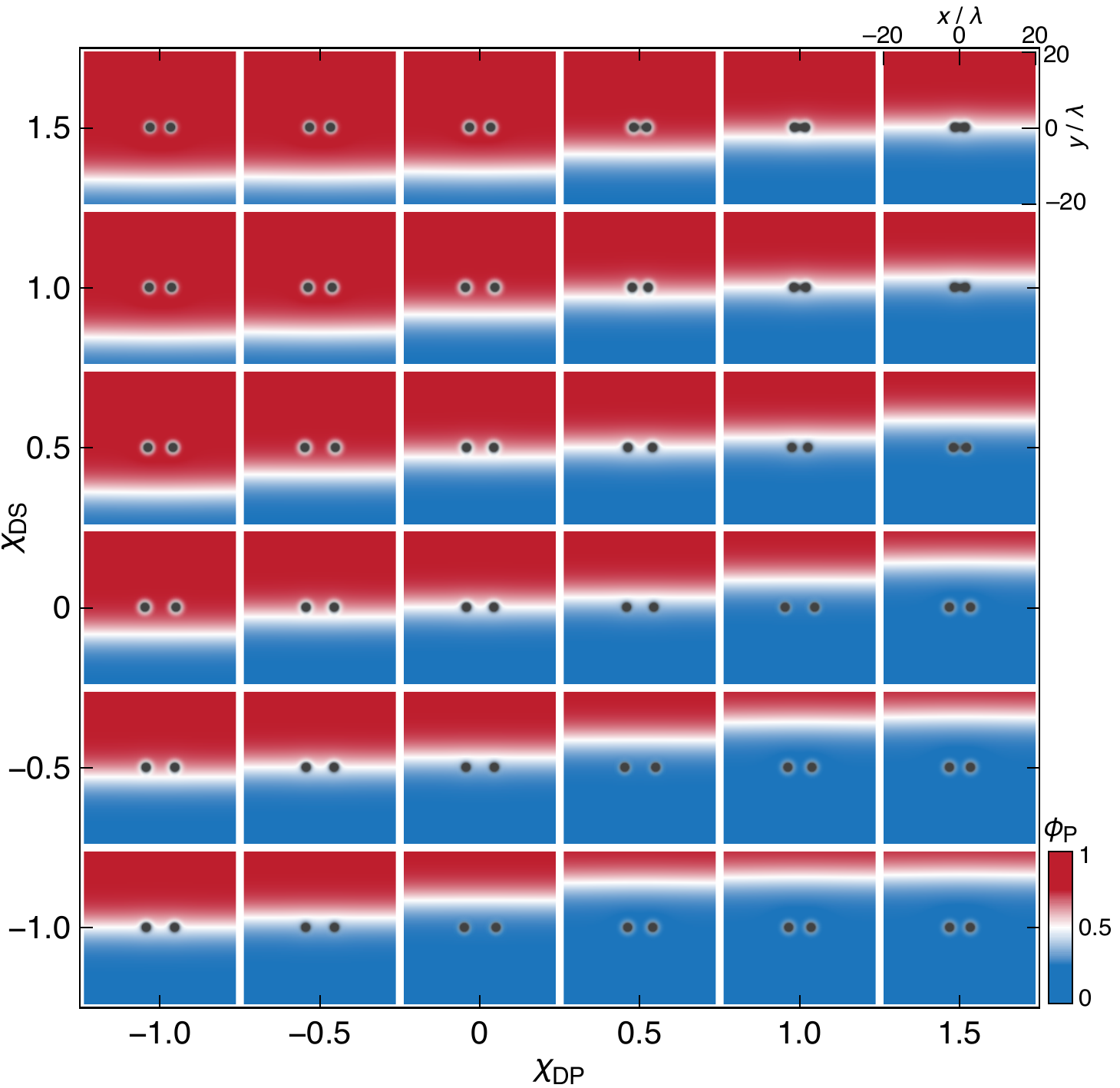}
	\caption{
    Two-dimensional cross-sectional profiles of the protein volume fraction ($\phi_{\rm P}$), obtained from three-dimensional simulations of two parallel filaments in a phase-separated solution. Both the protein concentration field and the inter-filament separation are equilibrated to minimize the Flory--Huggins free energy. The cross sections are taken in the $x$--$y$ plane perpendicular to the filament axes. The grid systematically varies the filament--protein interaction ($\chi_{\rm DP}$, columns) and the filament--solvent interaction ($\chi_{\rm DS}$, rows), with the protein--solvent interaction parameter fixed at $\chi_{\rm PS}=2.2$. In all simulations, the two straight filaments remain constrained to the plane $y=0$, while their separation along the $x$-axis is allowed to vary. The protein--solvent interface is initially positioned at $y=0$ and relaxes to its equilibrium position.
    }
	\label{Fig:wetting_2fiber}
\end{figure}

As demonstrated in Fig.~\ref{Fig:1fiber_flat}a, a negative $\Delta\chi$ favors wetting of the filament by the protein-rich phase, whereas a positive $\Delta\chi$ favors wetting by the solvent-rich phase. Adopting the continuum perspective shown in Fig.~\ref{Fig:1fiber_flat}b, we draw an analogy with classical wetting of a cylindrical object with an effective radius $R_{\rm eff}$. The equilibrium displacement of the interface relative to the fixed filament axis, $\delta$, serves as an indicator of wetting preference. We thus introduce a geometric dewettability parameter, $w \equiv \delta/R_{\rm eff}$. For an ideal cylindrical filament intersecting a planar fluid--fluid interface in the classical sharp-interface limit, this geometric parameter is given by Young's relation, $w = (\gamma_{\rm DP} - \gamma_{\rm DS}) / \gamma_{\rm PS}$, in the partial wetting regime \cite{gennes2004capillarity}, where $\gamma_{ij}$ denotes the respective interfacial tensions between the filament (D), protein (P), and solvent (S) phases. However, in our mesoscale phase-field model, directly evaluating $\gamma_{\rm DP}$ and $\gamma_{\rm DS}$ for a microscopic filament is highly nontrivial. Unlike a macroscopic cylinder with a sharp boundary, the filament is represented by a diffuse volume-fraction field, making the individual filament--fluid interfacial tensions difficult to define. Therefore, the geometric definition $w \equiv \delta/R_{\rm eff}$ provides a more practical measure of wetting behavior.

Figure~\ref{Fig:1fiber_flat}c plots the geometric dewettability parameter $w$ as a function of $\Delta\chi$. Here, the limits $w \to -1$ and $w \to 1$ characterize strong preferential wetting by the protein-rich and solvent-rich phases, respectively. Over the range of interaction parameters explored, the displacement approaches an apparent saturation value at strong preferential affinities, which we use to define the effective radius $R_{\rm eff}$. As indicated in Fig.~\ref{Fig:1fiber_flat}a, this effective radius ($R_{\rm eff} > 10\lambda$) is significantly larger than the characteristic kernel radius $\lambda$ [Eq.~(\ref{Eq:kernel})]. We emphasize that $R_{\rm eff}$ serves as a geometric normalization length in our diffuse-interface model rather than the physical radius of the filament. In classical sharp-interface theory, the equilibrium displacement is uniquely determined by Young's relation only in the partial wetting regime, since a completely wetted filament can detach from the interface and reside anywhere within its preferred bulk phase in the absence of additional forces.

While the parameter difference $\Delta\chi$ successfully predicts the wetting behavior for a single fixed filament, characterizing the interactions between multiple filaments requires specifying $\chi_{\rm DP}$ and $\chi_{\rm DS}$ independently. To investigate these interactions, we consider two parallel straight filaments constrained to the plane $y=0$, with the protein--solvent interface initially positioned in the same plane. Both the protein concentration field and the separation between the filaments along the $x$-axis are allowed to relax to minimize the Flory--Huggins free energy. Figure~\ref{Fig:wetting_2fiber} illustrates the resulting equilibrated cross-sectional profiles across the $\chi_{\rm DP}$ and $\chi_{\rm DS}$ parameter space. Consistent with our single-filament analysis, $\Delta\chi$ primarily governs the relative positioning of the filaments with respect to the interface. However, the equilibrium separation between the two filaments also depends on the individual values of $\chi_{\rm DP}$ and $\chi_{\rm DS}$. For a constant $\Delta\chi$, the inter-filament separation becomes remarkably small when both parameters are shifted to large positive values. Physically, this implies that the filaments strongly disfavor contacts with both protein and solvent, consequently favoring filament--filament association to reduce unfavorable contacts with the surrounding fluid. These results suggest two distinct roles of filament--fluid interactions for deformable filaments: $\Delta\chi$ primarily governs their spatial localization (partitioning into the bulk phases or adsorbing to the interface), whereas the individual values of $\chi_{\rm DP}$ and $\chi_{\rm DS}$ also regulate the effective interactions between filament segments. For a flexible filament, effective attraction between distant segments of the same filament can favor compact conformations if the energetic gain outweighs the elastic and entropic costs of compaction, whereas weaker or repulsive interactions can favor more expanded conformations. Finally, both Figs.~\ref{Fig:1fiber_flat} and~\ref{Fig:wetting_2fiber} reveal an inherent symmetry upon exchanging the protein and solvent components. Specifically, the system remains invariant under the simultaneous exchange $\phi_{\rm P}\leftrightarrow\phi_{\rm S}$ and $\chi_{\rm DP}\leftrightarrow\chi_{\rm DS}$ (equivalently, $\Delta\chi\to-\Delta\chi$). This symmetry follows from the equal effective molecular sizes of the protein and solvent components ($M_{\rm P}=M_{\rm S}$), as assumed in Eq.~(\ref{Eq:FH}).

\subsection{Verification of Twisting Instability} \label{Sec:Instability}

The analysis of wetting behavior in the previous subsections assumed straight and rigid filaments, thereby isolating the thermodynamic interactions of the Flory--Huggins mixture. Before proceeding to the fully coupled elastocapillary analysis, we validate the elastic formulation of our model by reproducing the classical Michell buckling instability of a closed elastic ring \cite{michell1889stability, goriely2006twisted}. This provides a benchmark for the interplay between bending and twisting elasticity. To isolate the mechanical response, we omit the surrounding composition fields and thermal fluctuations, retaining only a short-range steric repulsion to prevent filament self-intersection. When a naturally straight filament is closed into a loop, its equilibrium configuration is a planar circle in the absence of torsional stress. For this planar configuration, ${\rm Wr}=0$, so the imposed excess linking number is entirely stored as excess twist ($\Delta{\rm Lk}=\Delta{\rm Tw}$). As the excess linking number increases beyond a critical threshold, the planar ring becomes mechanically unstable and buckles into a writhed configuration to relieve torsional stress. Analytically, the critical excess linking number is given by $|\Delta{\rm Lk}_{\rm c}|=\sqrt{3}EI/(GJ)$ \cite{michell1889stability, goriely2006twisted}, where $EI$ and $GJ$ are the bending and twisting rigidities, respectively.

\begin{figure}[!t]
	\centering
	\includegraphics[width=1\linewidth]{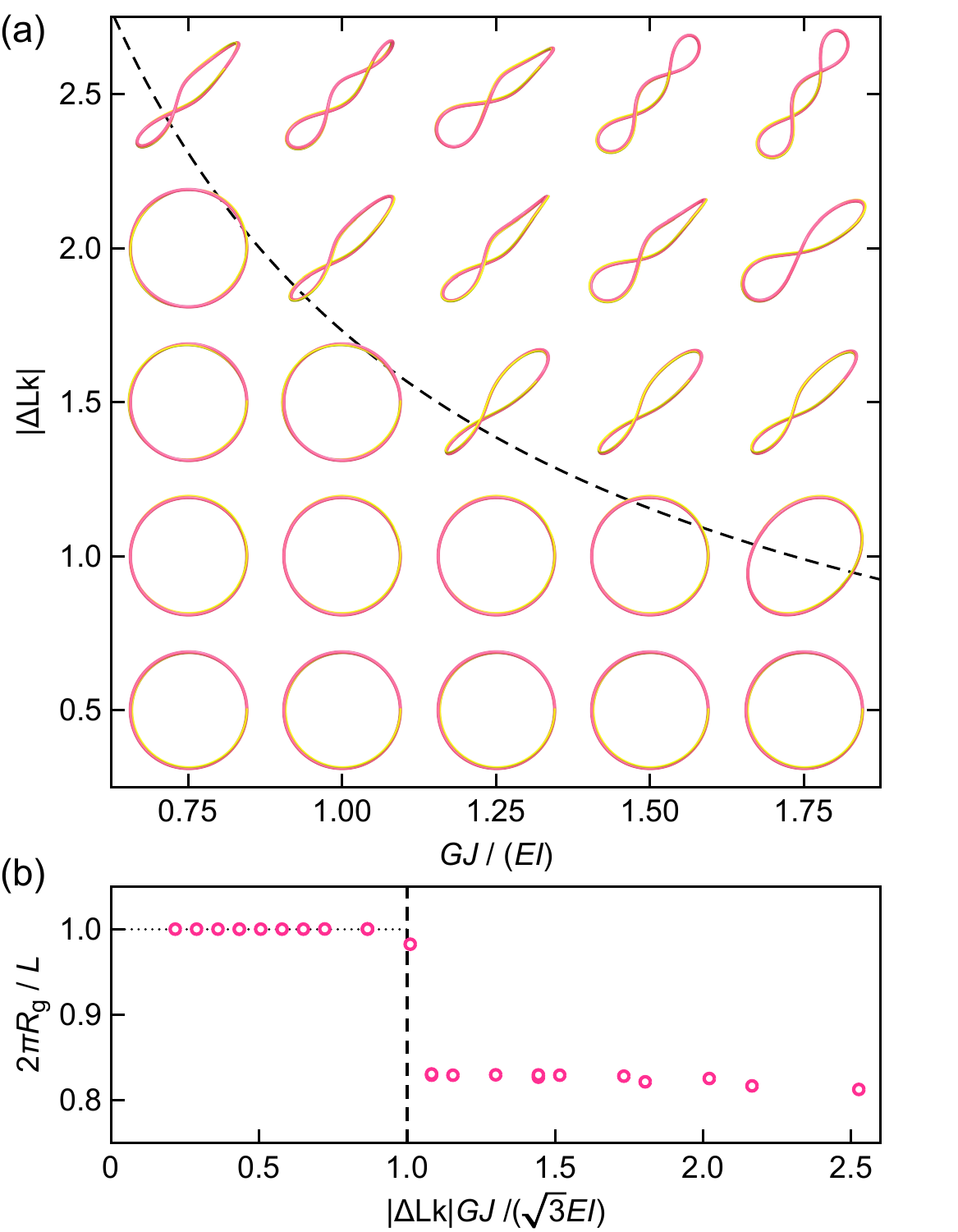}
	\caption{
    Michell's buckling instability of a closed elastic ring. (a) Equilibrated filament conformations as a function of the excess linking number $|\Delta{\rm Lk}|$ and the twisting-to-bending rigidity ratio $GJ/(EI)$. The dashed curve indicates the theoretical stability boundary, $|\Delta{\rm Lk}_{\rm c}|=\sqrt{3}EI/(GJ)$ \cite{michell1889stability, goriely2006twisted}, beyond which the planar circular configuration becomes mechanically unstable. In the depicted conformations, the pink and yellow lines represent the filament centerline and its associated material frame, respectively, with the latter visually encoding the excess linking number. (b) The normalized radius of gyration, $2\pi R_{\rm g}/L$ (where $L$ is the filament contour length), plotted against the normalized excess linking number, $|\Delta{\rm Lk}|/|\Delta{\rm Lk}_{\rm c}|=|\Delta{\rm Lk}|GJ/(\sqrt{3}EI)$. Each data point corresponds to an equilibrated state from (a), and the vertical dashed line marks the theoretical instability threshold.
    }
	\label{Fig:Michell}
\end{figure}

Figure~\ref{Fig:Michell}a illustrates the equilibrated filament conformations as a function of the excess linking number $|\Delta{\rm Lk}|$ and the ratio of twisting to bending rigidities $GJ/(EI)$. The theoretical stability boundary, $|\Delta{\rm Lk}_{\rm c}|=\sqrt{3}EI/(GJ)$, marks the critical threshold beyond which the planar circular ring becomes mechanically unstable and buckles into a writhed configuration. Furthermore, Fig.~\ref{Fig:Michell}b plots the normalized radius of gyration, $2\pi R_{\rm g}/L$ (where $L$ is the filament contour length), as a function of the normalized excess linking number $|\Delta{\rm Lk}|/|\Delta{\rm Lk}_{\rm c}|=|\Delta{\rm Lk}|GJ/(\sqrt{3}EI)$. A value of unity for $2\pi R_{\rm g}/L$ corresponds to a perfectly circular ring, whereas values below unity indicate a departure from the circular configuration. The observed buckling threshold agrees with the theoretical prediction, confirming that our elastic-rod formulation accurately reproduces the classical Michell instability.

\subsection{Elastocapillary Behavior of Supercoiled DNA in Protein Solutions}
\label{Sec:ElastoCapillary}

\begin{figure*}[!t]
	\centering
	\includegraphics[width=1\linewidth]{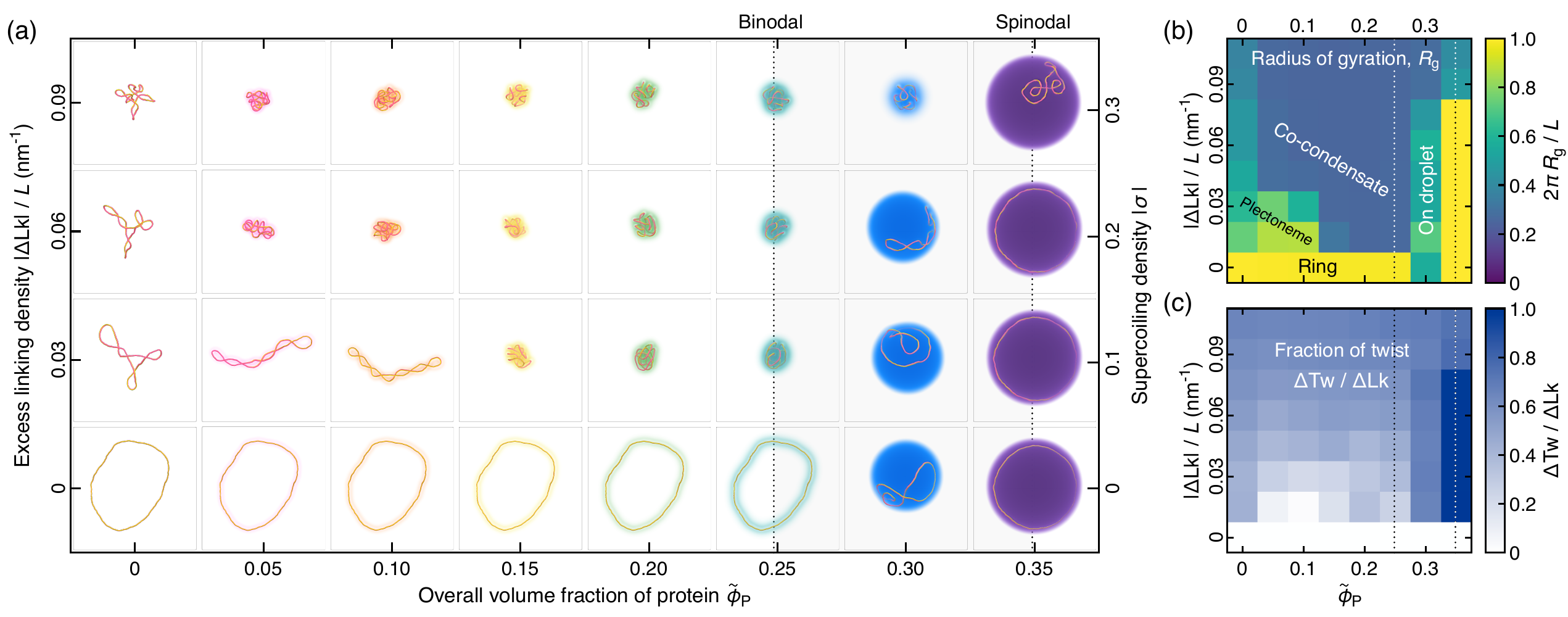}
	\caption{
    Elastocapillary phase diagram of supercoiled DNA in protein solutions.
    (a) Representative DNA conformations across the parameter space of the global protein volume fraction $\tilde\phi_{\rm P}$ and the absolute excess linking density $|\Delta{\rm Lk}|/L$. The linking density is related to the standard supercoiling density through $|\sigma|=|\Delta{\rm Lk}|h/L$, where $h\approx3.4\,\mathrm{nm}$ is the relaxed double-helical pitch. For the DNA-free protein--solvent mixture at $\chi_{\rm PS}=2.2$, the binodal ($\phi_{\rm P}^{\rm sat}\approx0.249$) marks the onset of thermodynamically favored bulk phase separation, while the spinodal ($\phi_{\rm P}^{\rm sp}\approx0.349$) marks the loss of linear stability of the homogeneous solution. Between these boundaries, the homogeneous solution is metastable. All simulations are initialized from a closed circular DNA loop with a contour length of $L=200\,\mathrm{nm}$. Representative dynamical evolutions are shown in Movie~1.
    (b) Heat map of the normalized DNA radius of gyration, $2\pi R_{\rm g}/L$, quantifying the degree of DNA compaction.
    (c) Heat map of the twist-to-linking ratio, $\Delta{\rm Tw}/\Delta{\rm Lk}$, characterizing the partitioning of excess linking number between twist and writhe. At $\Delta{\rm Lk}=0$, this ratio is undefined. Both heat maps correspond to the parameter space shown in (a), with values averaged over the late-time portions of the simulation trajectories following initial relaxation.
    }
	\label{Fig:phase_diagram}
\end{figure*}

Having separately investigated the elastic mechanics of the filament and the capillary interactions of the ternary mixture, we now combine these contributions to explore the coupled elastocapillary behavior. Specifically, we examine how the interplay between DNA supercoiling and protein concentration influences the global DNA conformation, as shown in Fig.~\ref{Fig:phase_diagram}. Our analysis focuses on two primary variables: the absolute excess linking density $|\Delta{\rm Lk}|/L$ and the overall protein volume fraction $\tilde\phi_{\rm P}=\int\phi_{\rm P}\,{\rm d}^3\mathbf{x}/\int{\rm d}^3\mathbf{x}$. The linking density is related to the DNA supercoiling density through $|\sigma|=|\Delta{\rm Lk}|h/L$ \cite{vologodskii1994conformational}, where $h\approx3.4\,\mathrm{nm}$ is the relaxed double-helical pitch. To parameterize the model at biologically relevant length scales, we set the Gaussian kernel radius to $\lambda=1\,\mathrm{nm}$ and the Flory--Huggins lattice number density to $\rho_0=50\,\mathrm{nm}^{-3}$. For simplicity, we set the filament--solvent and filament--protein interaction parameters to zero ($\chi_{\rm DP}=\chi_{\rm DS}=0$), while maintaining the protein--solvent repulsion at $\chi_{\rm PS}=2.2$. For the corresponding DNA-free protein--solvent mixture, the dilute-branch binodal corresponds to the saturation volume fraction $\phi_{\rm P}^{\rm sat}\approx0.249$, while the dilute-branch spinodal is located at $\phi_{\rm P}^{\rm sp}\approx0.349$. Just above the spinodal, the second derivative of the bulk mixing free-energy density with respect to $\phi_{\rm P}$ is negative, rendering the homogeneous solution unstable to small, long-wavelength concentration fluctuations. Both boundaries are indicated in Fig.~\ref{Fig:phase_diagram}a. Thermal fluctuations of the filament are included, with a bending persistence length of $\ell_{\rm pb}=50\,\mathrm{nm}$ and a total DNA contour length of $L=200\,\mathrm{nm}$. Finally, to impose a conserved linking-number constraint, we model DNA as a closed elastic loop initialized in a planar circular configuration.

In the absence of protein ($\tilde\phi_{\rm P}=0$), DNA adopts a thermally fluctuating, expanded ring configuration at zero supercoiling (Fig.~\ref{Fig:phase_diagram}a). As the magnitude of the imposed supercoiling increases, DNA buckles into a writhed, plectonemic conformation, consistent with the Michell instability verified above. When protein is introduced at concentrations below the binodal ($0<\tilde\phi_{\rm P}<\phi_{\rm P}^{\rm sat}$), a thin protein-enriched wetting layer develops around DNA. This wetting layer mediates an effective attraction between nearby DNA segments, stabilizing more compact and strongly writhed conformations compared with the protein-free case. The degree of DNA compaction is quantified by the normalized radius of gyration, $2\pi R_{\rm g}/L$, shown in Fig.~\ref{Fig:phase_diagram}b. The corresponding redistribution of excess linking number between twist and writhe is characterized by the twist-to-linking ratio, $\Delta{\rm Tw}/\Delta{\rm Lk}=1-{\rm Wr}/\Delta{\rm Lk}$, shown in Fig.~\ref{Fig:phase_diagram}c. In the extended plectonemic regime, protein wetting promotes further twist-to-writhe conversion, thereby enhancing DNA compaction. At sufficiently high supercoiling densities and protein volume fractions, yet still below the bulk phase-separation threshold, DNA ultimately collapses into a compact structure surrounded by a locally protein-enriched region, forming a DNA--protein co-condensed state. In contrast, DNA lacking supercoiling remains extended and does not undergo co-condensation under the conditions explored here. In our companion study \cite{liu2026supercoiling}, we further investigate the kinetics and a reduced energy landscape of DNA--protein co-condensation, demonstrating that supercoiling can lower or even eliminate the energy barrier separating metastable extended DNA conformations from compact co-condensed states.

At protein concentrations above the binodal boundary, bulk protein--solvent phase separation becomes thermodynamically favorable, leading to the formation of distinct protein-rich condensates in our simulations (Fig.~\ref{Fig:phase_diagram}a). Since $\chi_{\rm DP}=\chi_{\rm DS}=0$ and the protein--solvent mixture is symmetric, DNA has no intrinsic preference for either bulk phase. Instead, DNA preferentially localizes at the protein--solvent interface, where its presence reduces unfavorable contacts between protein and solvent. As previously established in Fig.~\ref{Fig:wetting_2fiber}, DNA segments exhibit relatively weak mutual attraction at the interface when $\chi_{\rm DP}=\chi_{\rm DS}=0$, resulting in expanded, quasi-two-dimensional conformations distributed over the droplet surface (Fig.~\ref{Fig:phase_diagram}a, $\tilde \phi_{\rm P} = 0.3$ and $0.35$).

Between the binodal and spinodal boundaries of the DNA-free mixture (Fig.~\ref{Fig:phase_diagram}a, $\tilde\phi_{\rm P}=0.25$ and $0.3$), the homogeneous bulk solution is metastable, and droplet formation proceeds through nucleation. In our simulations, protein-rich droplets emerge near moderately supercoiled DNA, suggesting that the wetted filament can serve as a fluctuating template for droplet nucleation (Movie~1). At higher supercoiling densities, however, DNA can collapse into a localized DNA--protein co-condensate before larger droplets develop ($\tilde\phi_{\rm P}=0.3$, $|\Delta{\rm Lk}|/L=0.09\,\mathrm{nm}^{-1}$). The localized structure does not develop into larger protein-rich droplets within the simulation timescale (Movie~1).

Above the spinodal boundary of the DNA-free mixture (Fig.~\ref{Fig:phase_diagram}a, $\tilde\phi_{\rm P}=0.35$), rapid demixing occurs in our simulations, consistent with spinodal decomposition. In this regime, protein-rich domains form before DNA undergoes substantial compaction and twist-to-writhe conversion (Movie~1). The resulting localization of DNA at the droplet interface geometrically constrains its conformational rearrangements, potentially hindering further writhe formation and compaction. Consequently, at intermediate supercoiling densities, DNA remains in an expanded configuration distributed over the droplet surface despite retaining considerable torsional stress ($\tilde\phi_{\rm P}=0.35$, $|\Delta{\rm Lk}|/L=0.03$ and $0.06\,\mathrm{nm}^{-1}$). At the highest supercoiling density examined, however, DNA collapses within the interfacial region, suggesting that sufficiently strong torsional driving can facilitate compaction despite interfacial confinement ($\tilde\phi_{\rm P}=0.35$, $|\Delta{\rm Lk}|/L=0.09\,\mathrm{nm}^{-1}$; Movie~1).

\section{Discussion} \label{Sec:Conclusions}

In this work, we have developed a unified continuum framework for investigating the elastocapillary dynamics of twistable filaments coupled to multicomponent fluids. By integrating the stretching, bending, and twisting mechanics of an elastic rod with Flory--Huggins mixing thermodynamics and Cahn--Hilliard phase-field dynamics, we establish a consistent coupling between filament mechanics and the three-dimensional composition field of the surrounding fluid. In particular, the Bishop-frame formulation provides an efficient treatment of the nonlocal torsional forces arising from linking-number constraints. By coarse-graining over molecular details, this framework allows us to investigate the mechanical and thermodynamic feedback between filament conformation and fluid phase behavior at mesoscopic scales.

Our analysis demonstrates that torsional constraints can substantially modify the elastocapillary behavior of flexible filaments. By isolating the distinct energetic contributions, we show that torsional stress and capillary attraction act cooperatively to reshape filament conformations. Specifically, protein wetting generates effective attractions between nearby DNA segments, while supercoiling promotes writhed conformations that facilitate further compaction. At sufficiently high supercoiling densities and protein concentrations, these effects can drive DNA--protein co-condensation even below the threshold for bulk protein--solvent phase separation. At higher protein concentrations, however, bulk phase separation introduces additional interfacial constraints that can hinder DNA conformational rearrangements. These findings highlight how the interplay between torsional elasticity, capillary interactions, and fluid phase behavior can produce diverse filament conformations and structural transitions.

The present framework also offers several natural extensions, including reaction kinetics, spatially heterogeneous filament--fluid interactions, and active mechanical driving. For example, RNA produced during transcription has been shown to regulate the formation and dissolution of transcriptional condensates \cite{henninger2021rna}. By coupling Cahn--Hilliard dynamics with reaction kinetics, one could investigate how locally synthesized RNA influences filament wetting and elastocapillary compaction. Moreover, experimental studies have demonstrated sequence-dependent condensation of transcription factors along DNA \cite{morin2022sequence}. Incorporating spatially heterogeneous filament--fluid affinities, for example by varying the Flory interaction parameters $\chi_{\rm DP}$ and $\chi_{\rm DS}$ along the filament contour, could provide a route to controlling the localization and assembly of protein-rich droplets, potentially informing the design of spatially patterned soft matter structures. Furthermore, single-molecule experiments have demonstrated that loop-extruding SMC complexes can generate DNA twist \cite{janissen2024all}, motivating extensions that incorporate motor-driven forces and torsional loading. In such systems, the interplay between active forces, torsional stress, and capillary interactions may give rise to complex structural transitions beyond those captured by the present passive model.

Beyond DNA and genome organization, elastocapillary interactions between flexible filaments and liquid interfaces arise in a broad range of soft matter systems. For instance, recent experiments have demonstrated condensate-mediated capillary bundling and network remodeling of actin filaments and microtubules \cite{feigeles2025protein, gouveia2026capillary}. At larger scales, capillary forces can also induce the bending and spooling of synthetic fibers within liquid droplets \cite{elettro2016drop}. These systems motivate further investigation of how torsional constraints influence capillary-driven filament deformation and organization. In particular, extending our framework to multiple interacting filaments could help elucidate how torsional stresses affect filament bundling and the morphology of surrounding phase-separated domains. Together, these potential applications highlight the broader relevance of coupling filament elasticity and fluid phase behavior across biological and synthetic soft matter systems.

\textbf{Acknowledgement}. This work was supported by the National Science Foundation through Princeton University’s Materials Research Science and Engineering Center (DMR-2011750, DMR-2614599). H.Z. acknowledges the support from the Hellman Fellowship.

\bibliography{Model}

\end{document}